\documentclass[11pt,a4paper]{article}

\usepackage[margin=1in]{geometry}

\usepackage{graphicx}
\usepackage{multicol,multirow}
\usepackage{amsmath,amssymb,amsfonts}
\usepackage{mathrsfs}
\usepackage{amsthm}
\usepackage{rotating}
\usepackage{appendix}
\usepackage{bm}    
\usepackage{ifpdf}
\usepackage{subfigure}
\usepackage{soul}
\usepackage{caption}
\usepackage{yfonts}
\usepackage[T1]{fontenc}
\usepackage{newtxtext}
\usepackage{newtxmath}
\usepackage{textcomp}
 \usepackage{mathrsfs}
\usepackage{xcolor}
\usepackage{lipsum}
\usepackage[dvipsnames]{xcolor}
\usepackage[colorlinks,allcolors=blue]{hyperref}
\usepackage{bm} 
\usepackage{comment} 
\usepackage{float}  
 \newcommand{\sinq}[1]{ \sin\left(\frac{\pi #1}{2N}\right)}

\newtheorem{theorem}{Theorem}[section]
\newtheorem{lemma}[theorem]{Lemma}
\theoremstyle{definition}
\newtheorem{remark}[theorem]{Remark}

\newtheorem{definition}{Definition}

\numberwithin{equation}{section}

\def\tQ{\widetilde{Q}}

\title{Toda model in normal mode space:
       A frequency analysis perspective}

\author{
    Ewan Dalgliesh,
    Nataliya Balabanova,
    and Helen Christodoulidi
    \\
    \\
    \small School of Engineering and Physical Sciences,
    \\
    \small University of Lincoln,
    Lincoln LN6 7TS, UK
}

\date{}

\begin{document}

\maketitle
\abstract{In this work we investigate the integrable Toda model in normal mode space,  with particular emphasis on its frequency spectrum. Starting from the harmonic limit, when the first normal mode is initially excited, we show that Toda dynamics can be described by those of a solvable system, obtained from truncating the Fermi--Pasta--Ulam--Tsingou--$\alpha$ system to cubic  normal mode  interactions of the form $n, m, |n-m|$. Based on this simplified system, we then derive the frequency trees generated from the seed frequency $\omega_1$ through a recursive set expression.
We analyse the hierarchy of the linearly resonant frequencies and their corresponding amplitudes, that exhibit scaling laws equivalent to those of the $q$-breathers in the Fermi--Pasta--Ulam--Tsingou--$\alpha$ system.  
At higher energies, we study the emergence of additional frequencies and their amplitudes. We initially associate these frequencies with combinations of linear frequencies, and subsequently we examine their deviations from their harmonic values as the energy of the Toda system increases.

}

\section{Introduction}

The Toda lattice \cite{toda1970waves} is an intriguing dynamical system for its complexity as a many-body nonlinear Hamiltonian structure, and its remarkable property of being complete integrable. This one-dimensional chain of  particles, coupled under exponential nearest-neighbour interactions, represents a finite-dimensional analogue of the Korteweg-de Vries partial differential equation, renown for its soliton solutions \cite{ZK}. Historically, the complete integrability of the Toda lattice was proved by H{\' e}non and Flaschka \cite{Henon,Flaschka} in two consecutive papers published in the same volume of {\it Physical Review B} in 1974. 
The Toda lattice lies at the intersection of several areas of mathematics and theoretical physics: from symplectic geometry and integrable systems theory to perturbation theory and statistical mechanics. Although it is not straightforward, it has connections with ergodic theory  \cite{Baldovin2021}, chaos and Lyapunov exponents \cite{Benettin18, Lando}, and even with molecular dynamics \cite{Benettin23}.

One of the most fascinating applications of the Toda model arises from truncating its exponential potential to finite-order polynomials, yielding classes of non-integrable systems, such as Fermi-Pasta-Ulam-Tsingou (FPUT) type of models. In particular, third and fourth order truncations of the Toda potential lead to the  FPUT--$\alpha$ and $\alpha+\beta$ models,  respectively, well-known for their persistent normal mode recurrences, energy localisation and slow route to thermalisation. 
A deeper understanding of the properties of integrable systems could bring us closer to resolving open questions in statistical mechanics and ergodicity.
We highlight recent approaches in studying the FPUT model through the lens of the integrable Toda model \cite{Ferguson,  benettin2013fermi, Bambusi15, EPL2017, CE2019, Ponno2020, Christodoulidi2025}.  
Moreover, the first integrals of Toda have been proved  to be adiabatic invariants of the FPUT system \cite{Ponno2020}.
The non-ergodic FPUT dynamics is similar to Toda's dynamics
\cite{Ferguson}. 
Motivated by this observation, \cite{CE2019, Christodoulidi2025} employed the Toda integrals to investigate ergodicity in the FPUT problem, finding a smoother energy per particle threshold of the form $\varepsilon_c \propto 1/N^2$, that coincides with earlier numerical findings by \cite{Casetti}, and is in contrast to the theoretically derived FPUT--$\alpha$ energy threshold $\varepsilon_c \propto 1/N^4$ \cite{Shepelyansky, Bambusi15}. For recent developments on the Toda integrals as FPUT's adiabatic invariants, we refer the reader to  \cite{Christodoulidi2025, GPP2026, Bambusi26}.

The natural setting for studying the Toda model is in Flaschka variables through the Lax matrix representation of its equations of motion \cite{Flaschka}. In this work, however, we adopt a less conventional approach by investigating the model in normal mode coordinates, which provide the most widely used framework for studying FPUT-type  models.  Motivated by the extensive literature on the FPUT paradox, we shift our focus to the evolution of the normal modes in Toda solutions, and in particular, on the frequency spectrum that emerges from its dynamics, when a low-frequency mode is initially excited.

In the Toda lattice, near-resonances are not expected to lead to ergodic or chaotic behaviour, since the dynamics remain integrable for any system parameters. Consequently, any energy drift in Fourier phase space is an integrable phenomenon. We  use the Toda frequencies as a vehicle to identify integrable-like near-resonances that might appear in its `FPUT truncations'.  
Such an analysis is far from straightforward: even the Chirikov overlap criterion fails in this case \cite{izrailev1966statistical, Shepelyansky}. The resonance overlap criterion predicts the onset of `stochasticity' through  resonance overlaps when the perturbation-induced frequency shift becomes larger than the separation of two linear frequencies, provided that the underlying system is non-integrable.
In a different direction, the authors in \cite{Onorato2015,Onorato2018,Onorato2026} investigate $k-$wave resonant interactions among the linear frequencies of periodic FPUT models.
These studies provide a new insight to the structure of frequency resonances and the mechanisms leading to thermalisation in non-integrable lattices. We quote here 
 the authors' exploration of resonances for the Toda case \cite{Onorato2015}: `{{\it{We underline
that the Toda lattice has the same linear dispersion relation as the $\alpha$--FPU and, therefore, the possible resonant manifolds,
being based on linear frequencies, are exactly the same. }
{\it[...] For the Toda lattice, the same
canonical transformation can be performed and the
three wave interactions be removed}'.}

The main aim of this work is to analyse the frequency spectrum of the Toda lattice in normal mode space.
We first derive the Toda Hamiltonian and its equations of motion in normal mode coordinates, expressing them as infinite series of arbitrary orders $m$.  We also derive the number of effectively interacting modes coupled at any order $m$. We then investigate the model in two energy regimes: the harmonic limit and the higher energy regime, when the first normal mode is initially excited. 
The choice of the initial condition is twofold: first of all for simplicity and secondly for understanding the frequency propagation from the lowest frequency to the higher ones.  
In the harmonic limit, we analyse a solvable dynamical system 
to which Toda and FPUT--$\alpha$ models converges. Interestingly, this system  is an integrable truncation of the FPUT--$\alpha$ model that exhibits richer dynamics than the coupled harmonic oscillators,
and yields an excellent approximation to the frequency couplings 
of both systems in that limit. We then identify the most strongly resonant frequencies for each mode $q$, together with their corresponding amplitudes and analyse their properties.  At higher energies of the Toda lattice, we perform a numerical study of the frequencies and their amplitudes, analysing the emergence of new frequencies originating from combinations of the harmonic ones that 
gradually drift away as the energy increases.

This paper is structured as follows. In Section \ref{sec: 2 models and notation}, we introduce the Toda Hamiltonian. In Section \ref{ssec: 3 the toda model in normal modes} we express the Toda Hamiltonian through normal modes by deriving Taylor expansions, the selection rule coefficients and compute  the total  number of selection terms for each order. Additionally, the equations of motion are derived and stated.  
In Section \ref{sec: 411 harmonic limit} we study the harmonic limit of the Toda system when the first normal mode is initially excited. We show that a completely solvable truncation of the FPUT system accurately describes Toda dynamics. 
We present explicit solutions, provide the sets of frequencies associated with them, identify conditions for linear resonance and study the asymptotic behaviour of the frequency amplitudes for varying system sizes. 
In Subsection \ref{sec:Toda's solutions in the harmonic limit} we present the explicit forms of the solutions for a few low modes and in Subsection \ref{sec: magnitudes} we build the hierarchy of coefficients for the generic case, and carry out  analytical asymptotic analysis. 
We then focus on mode $q=8$ to compare the analytical predictions with numerical results for varying system size $N$. 
Section \ref{HEn=6} deals with a numerical study of frequencies at moderate energies. We derive the approximations of the most dominant frequencies, compare them to the harmonic frequencies and determine a minimal number of frequencies that gives a good approximation to the numerical solutions.  In Subsection \ref{sec:5.1} we study in detail the deviation of the dominant frequencies from their harmonic counterparts. In particular, we showcase  numerical simulations that pinpoints the emergence of new frequencies depending on the initial amplitude.

\section{Models and notation}
\label{sec: 2 models and notation}
Fermi, Pasta, Ulam and Tsingou \cite{fer55} considered the one--dimensional 
lattice consisting of $N$ weakly nonlinearly coupled oscillators. The 
dynamics of this model is described by the Hamiltonian:
\begin{equation}
\label{fpuham} 
H_{FPUT}=\sum_{n=0}^{N-1} \big[ \frac{1}{2} p_n^2 
+ \frac{1}{2} (q_{n+1}-q_n)^2 + \frac{\alpha} {3} (q_{n+1}-q_n)^3 \big]
\end{equation}
where $q_n$ is the $n$--th particle's displacement with respect to 
equilibrium and $p_n$ its canonically conjugate momentum. Fixed boundary 
conditions are imposed by setting $q_0=q_{N}=p_0=p_N=0$. 

In the  harmonic limit for $\alpha =0$, the  
canonical transformation 
\begin{equation}
\label{transformation}
(Q_k,P_k) = 
\sqrt{\frac{2}{N}}\sum_{n=1}^{N-1} (q_n,p_n) \sin \frac{n k\pi}{N} 
\end{equation}
defines the normal modes and their energies 
$$E_k= \frac{1}{2} (P_k^2+ \omega_k ^2 Q_k^2), \quad \omega _k = 2 \sin{ \frac{k \pi}{2N}} , \quad k=1,\ldots,N-1 .$$

In this paper, we are interested in studying  the integrable Toda model in these variables. 
For simplicity, we denote the relative displacements by $\delta q_n=q_{n+1}-q_n$ and we fix the value of $\alpha$ to one. 
The Toda Hamiltonian \cite{toda1970waves}  then  takes the form  
\begin{equation}   \label{B1a}
    H_{T}=  \sum_{n=0}^{N-1} \big[ \frac{1}{2} p_{n}^{2} + 
\frac{ e^{2 \delta q_n} -1}{4   } \big] \quad, 
\end{equation}
and the FPUT $\alpha$--Hamiltonian is the  third-order truncated polynomial of the Taylor expansion of  the 
exponentials, $H_T=H_{FPUT}+{\cal O}([\delta q_n]^4)$, since 
\begin{equation}   \label{B2a}
    H_{T}=  \frac{1}{2} \sum_{n=1}^{N-1}   p_{n}^{2} + 
 \sum_{n=0}^{N-1} \sum_{m=2}^{+\infty} \frac{2^{m-2} (\delta q_n)^m}{m!} \quad .
\end{equation}

\section{The Toda model in normal modes}
\label{ssec: 3 the toda model in normal modes}
The Toda Hamiltonian (\ref{B1a}), and its expansion (\ref{B2a}), are expressed in normal modes through the canonical transformation (\ref{transformation}). By considering the rescaled normal mode positions 
\begin{equation} \label{eq: tildes}
 \Tilde{Q}_k =  \omega_k Q_k 
 \end{equation}
the term $\delta q_n$ becomes 
\begin{equation}   \label{dxn}
 \delta q_n = \sqrt{\frac{2}{N}} \sum_{k=1}^{N-1} \Tilde{Q}_k \cos{ \frac{(2n+1) k \pi  }{2N}}    \quad,
\end{equation}
and the higher order terms $(\delta q_n)^m$ satisfy  
\begin{equation}   \label{dxnm}
\sum _{n=0}^{N-1} (\delta q_n)^m = \frac{N}{\sqrt{2^m N^m}} \sum_{\mathbf{k}_m} C^{(m)}_{\mathbf{k}_m} \Tilde{Q}_{k_1} \ldots \Tilde{Q}_{k_m} \quad,    
\end{equation}
where the sum over $\mathbf{k}_m = (k_1, \ldots, k_m)$ is taken over all possible values of $k_1, \ldots, k_m$, ranging from $1$ to $N-1$, and the selection rule coefficient $C^{(m)}$ at order $m$ is given by 
\begin{equation}   \label{cm}
C^{(m)}_{\mathbf{k}_m} =  \sum _{ \mathbf{\sigma } \in \{ -1, +1 \} ^m } \sum _{l=0}^{\lfloor \frac{m-1}{2} \rfloor} (-1)^l \delta_{<\mathbf{\sigma }, \mathbf{k }_m>, \pm 2lN} 
\end{equation}
(see \ref{appendixA} for derivation).
The Kronecker delta term $\delta_{<\mathbf{\sigma }, \mathbf{k }_m>, \pm 2lN} $ 
selects those combinations of $\pm k_1 \pm k_2\ldots \pm k_m $, which produce $2 l N$, for $l=0,\ldots,  \lfloor \frac{m-1}{2} \rfloor$ at a given order $m$. 

The total number of selection terms at each $m$ in (\ref{dxnm}), denoted by  
$\mathcal{N}^{(m)}$,  is given by
\begin{equation}
    \mathcal{N}^{(m)} = \frac{2^{m-1}(N-1)}{N}\left[(N-1)^{m-1} + (-1)^{m}\right]
\end{equation}
(see \ref{appendixB} for proof).

The Toda Hamiltonian (\ref{B2a}) in normal mode space under the transformation (\ref{transformation}) becomes \footnote{The definition of the selection rule coefficient $C^{(m)}_{\mathbf{k}_m}$ (\ref{cm}) includes a $\pm$ sign in front of every single mode $k_i$. Comparing with the literature, the sign of the first mode number produces an extra factor $2$, which simplifies with the $1/2$ factor in both 
the Hamiltonian (\ref{B2a}) and equations of motion (\ref{eqns}).
} 
\begin{equation}   \label{B3a}
    H_{T}=  \frac{1}{2} \sum_{q=1}^{N-1}   P_{q}^{2} + 
\frac{ 1}{2} \sum_{m=2}^{+\infty} \frac{ 1}{ m! } \sqrt{\frac{2}{N}}^{m-2}  \sum_{\mathbf{k}_m} C^{(m)}_{\mathbf{k}_m} \Tilde{Q}_{k_1} \ldots \Tilde{Q}_{k_m}  \quad .  
\end{equation}

\subsection{Equations of motion}
The equations of motion of the Toda Hamiltonian  (\ref{B3a}) in normal mode space take the form
\begin{equation}   \label{eqns}
\ddot{Q}_{q} = - \frac{  \omega_q}{2} \sum_{m=2}^{+\infty} \frac{ 1}{ (m-1)! } \sqrt{\frac{2}{N}}^{m-2}  \sum_{\mathbf{k}_{m-1}} C^{(m)}_{q,\mathbf{k}_{m-1}}
\Tilde{Q}_{k_1} \ldots \Tilde{Q}_{k_{m-1}}    \quad .
\end{equation}
By expanding  (\ref{eqns}) we get 
\begin{align} \label{eqnsexpanded}
\ddot{Q}_{q} = - \omega_q \tQ_q 
- \frac{\omega_q}{2! \sqrt{2 N}} \sum_{k_1,k_2 =1}^{N-1}
C^{(3)}_{ q, k_1, k_2 }  \Tilde{Q}_{k_1}\Tilde{Q}_{k_2}  
- \frac{\omega_q}{3! N} \sum_{k_1,k_2,k_3 =1}^{N-1}
C^{(4)}_{ q, k_1, k_2, k_3  } \Tilde{Q}_{k_1}\Tilde{Q}_{k_2} \Tilde{Q}_{k_3}  - \ldots . 
\end{align}
where, in particular, third and fourth order selection rules have the form
\begin{align}
 C^{(3)}_{q,k_1, k_2 } &=  \sum _{  \pm   } \left( \delta_{ \pm  q \pm k_1 \pm  k _2, 0 } - \delta_{ \pm  q \pm k_1 \pm  k _2 , \pm 2N }  \right) \nonumber \\
C^{(4)}_{ q,k_1, k_2 , k_3} &=  \sum _{  \pm   } \left( \delta_{ \pm  q \pm k_1 \pm  k _2 \pm  k _3, 0 } - 
\delta_{ \pm  q \pm k_1 \pm  k _2 \pm  k _3 , \pm 2N }  \right)  \quad. \nonumber    
\end{align}
We note that the equations in (\ref{eqnsexpanded}), truncated at order $m=4$, represent the FPUT $\alpha + \beta$  system in normal mode space with $\alpha =1$ and $\beta =2/3$. For arbitrary values of $\alpha$, the corresponding Toda Hamiltonian has been reported in \cite{Ponno2011}.

We have numerically integrated both the FPUT $\alpha + \beta$ model in standard space and the truncated equations (\ref{eqnsexpanded}) in normal mode space to numerically verify the validity of the latter.

The selection rules coefficients $C^{(3)}_{q,k_1, k_2 }$ and $C^{(4)}_{ q,k_1, k_2 , k_3} $ can be simplified according to the normal mode number $q$ and order $m$. The explicit form of the equations of motion (\ref{eqnsexpanded})  up to order $m=4$ is the following  
\begin{align}
\label{eq: equations1}
       \ddot{\tQ}_q &= - \omega^2_q \Bigg\{  \tQ_q   +\frac{1}{\sqrt{2N}}\left[2\sum\limits_{i=1}^{N-q-1}\tQ_i\tQ_{i+q} + \sum\limits_{i=1}^{q-1}\tQ_{i}\tQ_{q-i}-\sum\limits_{i=N+1-q}^{N-1}\tQ_{i}\tQ_{2N-q-i}\right] \nonumber\\
       +&\frac{1}{N}\Bigg[\frac{1}{3}\sum\limits_{i,j=1, i+j<q}^{q-2}\tQ_{i}\tQ_{j}\tQ_{q-i-j} + \sum\limits_{i,j=1}^{N-2-q}\tQ_i\tQ_j\tQ_{i+j+q} + \sum\limits_{i,j=1}^{N-1}\tQ_i\tQ_j\tQ_{q+i-j} \nonumber\\-&\frac{1}{3}\sum\limits_{i,j=1, i+j<2N-q}^{N-1}\tQ_i\tQ_j\tQ_{2N-q-i-j} 
       -\sum\limits_{i,j=N+1-q}^{N-1}\tQ_i\tQ_j\tQ_{i+j+q-2N} -\frac{1}{3}\sum\limits_{i,j=q+2}^{N-1}\tQ_i\tQ_j\tQ_{2N+q-i-j}\Bigg] + \ldots\Bigg\}
\end{align}
with the detailed form of the equations presented in Appendix \ref{AppendixEqs}. \begin{remark}
    Note that expressions in certain indices can become negative or zero. For brevity, we do not present the exact summation limits but assume that they are such that all the indices $Q_i$ in \eqref{eq: equations1} lie between $1$ and $N-1$. 
\end{remark}
 
Given that the solutions of (\ref{eq: equations1}) are always quasiperiodic, these equations can be used to approximate the dominant frequencies and normal mode energies $E_q$ of the Toda system for a given initial condition. A significant application of this approach is approximating the original problem: `the FPUT dynamics in normal mode space' through its proximity to the Toda, rather than through the coupled harmonic oscillators.

\section{Toda's harmonic limit}
\label{sec: 411 harmonic limit}
We consider one of the most widely studied initial conditions in normal mode space, 
the excitation of the first normal mode, which in real space reads 
$$q_n = \sqrt{\frac{2}{N}} A \sin{\frac{n \pi}{N}}, \quad n=1, \ldots, N-1,$$ 
where $A=Q_1(0)$ is first mode's initial amplitude. The reason we have chosen the most classical `FPUT' initial condition for the Toda system is that it is the best starting point from a frequency analysis perspective. 
We monitor the deviation of the frequencies from their harmonic values  as the energy increases, passing through the FPUT recurrences stage  while remaining integrable but strongly nonlinear.

In what follows, we assume that the initial condition is the excitation of the first normal mode.  In the harmonic limit, this setup provides insight into the energy transfer from mode $q=1$, to the modes $2, 3, \ldots, N-1$, but most importantly, it offers a clear picture of the frequency trees that appear  before considering general initial conditions.

At very low energies, i.e. in the so-called  harmonic limit, the Toda model is a weak perturbation of the harmonic oscillators $H_0 = \sum_q E_q$. 
Let the initial amplitude $A=Q_1(0)<<1$ be such that 
the solution of the first equation remains very close to the harmonic one, i.e. 
\begin{equation}\label{Q1an}
Q_1(t) \approx A \cos{(\omega_1 t)} \quad.
\end{equation} Under such an assumption, one expects to have limited energy transfer from $q=1$ to mode $q=2$, and subsequently to mode $q=3$, and so on,  as is the case for $q$--breathers in the FPUT--$\alpha$ model \cite{Flach2005, Flach2006}, where the the energy spectrum decays exponentially with the wavenumber $q$.  

A natural starting point 
here is to consider a simple truncated system, which incorporates the  dominant terms $Q_i Q_{q-i}$ and their strongest interactions (effective initial spread of energy from $Q_1$), which we will then compare to the numerical solutions of the Toda model. Therefore, we define the system
\begin{equation}\label{recurrence}
    \begin{cases}
    \ddot{Q}_1 = - \omega^2_1 Q_1  \\
    \ddot{Q}_q = - \omega^2_q Q_q   - \frac{\omega_q}{\sqrt{2N}}  \sum\limits_{i=1}^{q-1}\omega_i \omega_{q-i} Q_{i} Q_{q-i}  , \quad 
   q > 1,
\end{cases}
\end{equation}

that ignores the \textit{`upper triangle'} $\{q, i , (q+i)\}$ FPUT--interactions and their reflections (if $q+i = N+k$ then $Q_{N+k} = - Q_{N-k}$), that together render the FPUT--$\alpha$ model non-integrable.  

Obviously, \eqref{recurrence} is a  solvable Hamiltonian system through a recursive procedure. The set of frequencies for each solution $\tQ_q(t)$ will be finite and denoted   by $\mathcal{D}_q$.
Under this notation, the 
general form of the solutions is a linear combination of trigonometric terms 
\begin{equation} \label{general_sol}
    Q_q(t) = A_q \cos{\left( \omega_q t
    \right)} +  \sum\limits_{ n=1  }^{|\mathcal{D}_q|-1} \frac{\mathcal{A}_n}{\omega_q^2 - \Omega_n^2} \cos{ \left( \Omega_n t \right)} \quad,
\end{equation} 
where $\Omega_n\in \mathcal{D}_q\backslash\{\omega_q\}$ and $\mathcal{A}_n$ are the  coefficients determined by successive recursions. 
We note that $\omega_q \neq \Omega_n$, $\forall \Omega_n \in \mathcal{D}_q \backslash \{ \omega_q \}$, which implies that exact resonances cannot occur in this setting\footnote{Exact resonances cannot occur under the assumption that $N=2^n$ in the system with fixed boundary conditions.}.

\subsection{Harmonic frequency analysis}\label{sub41: harmonic limit}
 The frequency trees that are generated by a single seed frequency $\omega_1$ in  \eqref{recurrence}  are  
\begin{equation} \label{Dq}
    \mathcal{D}_q  = \bigcup_{i=1}^{q-1} (\mathcal{D}_i \pm \mathcal{D}_{q-i}) \cup \{\omega_q\}, 
\end{equation}
where the addition and subtraction are Minkowski set operations, formed by all possible element-wise sums and differences of elements in $\mathcal{D}_i$ and  $\mathcal{D}_{q-i}$. Some examples of  such frequency sets are the following: \\
$\mathcal{D}_1 = \{ \omega_1 \}$, \\ 
$\mathcal{D}_2  = ( \mathcal{D}_1 \pm \mathcal{D}_1) \cup \{\omega_2 \} =\{0, 2 \omega_1, \omega_2 \}$, \\
$\mathcal{D}_3  =  (\mathcal{D}_1 \pm \mathcal{D}_2)\cup \{\omega_3 \} = \{ \omega_1, 3 \omega_1, \omega_1 \pm \omega_2 , \omega_3  \}$, \\
$\mathcal{D}_4  =  (\mathcal{D}_2 \pm \mathcal{D}_2) \cup \left( \mathcal{D}_1 \pm \mathcal{D}_3 \right) \cup \{\omega_4 \}= \{ 0,  2\omega_1,\omega_2 , 4 \omega_1,   2 \omega_2,  2 \omega_1 \pm \omega_2 , \omega_1 \pm \omega_3, \omega_4  \}$, \\
$\mathcal{D}_5  = (\mathcal{D}_1 \pm \mathcal{D}_4) \cup \left( \mathcal{D}_2 \pm \mathcal{D}_3 \right) \cup \{\omega_5 \}=  \{ \omega_1, 3\omega_1,\omega_1\pm \omega_2 ,\omega_3,  5 \omega_1,  \omega_1 \pm 2 \omega_2,  3 \omega_1 \pm \omega_2 , 2 \omega_1 \pm \omega_3, \omega_2 \pm \omega_3, \omega_1 \pm \omega_4  , \omega_5 \} .$ \\ 
 The zero element corresponds to the constant terms which appear in $Q_q(t)$. 
The frequencies which emerge  in \eqref{Dq}
are given by the recursive union of the sets  $\mathcal{D}_q$. We perform a simple analysis  of the frequencies in  $\mathcal{D}_q$, seeking  
those $\Omega_n \in \mathcal{D}_q \backslash  \{\omega_q\}$ that minimise the denominator $\omega_q^2 - \Omega_n^2$.\\
\noindent
\noindent
\begin{definition}
    We call the interaction between the  modes  $\{ q~ ; q_1, \ldots, q_{k-1} \}$   a \textit{near-resonant} $k$\textit{-wave interaction}, if it satisfies the relation      \[q = \sum_{n=1}^{k-1} k_n q_n, \quad k_n \in  \mathbb{N}^* \] 
    with $q_1, q_2, \ldots q_{k-1}$ distinct modes. 
\end{definition}
Note that above we assumed that all $k_n\in\mathbb{N}^*$, however, a single near resonant $k$-wave interaction corresponds to a number of frequencies in $\mathcal{D}_q$ of the form $\Omega = \sum\limits_{n=1}^{k-1}\pm k_n\omega_{q_n}$.
 Among all such corresponding frequencies, we single out a particular subset. 
\begin{definition}
We say that $\omega_q$ is \textit{linearly resonant} to the linear combination of frequencies \[\Omega = \sum\limits_{n=1}^{k-1} k_n \omega_{q_n}\] if the $k$-turple $\{q; q_1\ldots q_{k-1}\}$ is a near resonant $k$-wave interaction. 
\end{definition}

Effectively, linearly resonant frequencies are those that are both near resonant $k$-wave interactions and have positive coefficients. 
For low $q$ modes in the case of linear resonance we have  \[\omega_q - \Omega \approx \frac{1}{3} \left(\frac{\pi}{2N}\right)^3 \left(\sum_{n=1}^{k-1} k_n q_n^3 - q^3\right) . \]

\begin{lemma}\label{lemma1}
    For any mode $q$, the set $\mathcal{D}_q$ consists of elements of the form $\sum\limits_{n=1}^{k-1} \pm k_n\omega_{q_n}$,  as well as the element $\omega_q$, where the coefficients $k_n$ and modes $q_n$ are such that, for varying  admissible values of $k$, they form near-resonant $k-$wave
    interactions with modes $q, \ q-2, q-4, \ldots$.
    \end{lemma}
\begin{proof}
    The statement is  easy to see inductively. Assume that the property holds for all $\mathcal{D}_q$ with  $q<n$. Then since  $\mathcal{D}_n$ is formed by sets of the form $\mathcal{D}_l\pm\mathcal{D}_{n-l}$, by our inductive assumption, it contains all  possible  $k-$wave approximations for $\omega_n$ for different $k$.

    Assume that $n$ is even and consider $\mathcal{D}_l\pm\mathcal{D}_{n-l}\subset \mathcal{D}_n$ for some $l$. If $l$ is even then so is $n-l$ (and if $l$ is odd, then so is $n-l$). By the inductive assumption, the set $\mathcal{D}_l$ will contain all possible $k$-wave approximations for all even (odd) numbers smaller or equal to  $l$. The same property will hold for $\mathcal{D}_{n-l}$.  Hence, $\mathcal{D}_n$ will contain all possible $k$-wave approximations for numbers of the same parity as $n$ that are smaller or equal to $n$. The same logic can be applied when $n$ is odd, which concludes our proof.   
\end{proof}
\begin{remark}
    Strictly speaking, in  the set $\mathcal{D}_q$  the element $\sum\limits_{n=1}^{k-1}\pm k_n\omega_{q_n}$ is the same as $ \sum\limits_{n=1}^{k-1}\mp k_n\omega_{q_n}$ --  owing to the decomposition of the solutions of \eqref{recurrence} containing only cosines.
\end{remark}
\begin{lemma}
\label{st: lemma about best resonance}
    Among all $k-$wave approximations of $\omega_q$ of the form $\sum\limits_n k_n\omega_{q_n}$ the best is $\omega_1 + \omega_{q-1}$. 
\end{lemma}
The proof of this statement can be found in Section \ref{sec: proof}. 
\begin{remark}
    
    The expression $ \sin  \frac{\pi  (q-1)}{2 N} + \sin  \frac{\pi }{2 N} - \sin \frac{\pi  q}{2 N}$ is an increasing function in $q$ and a decreasing one in $N$. 
\end{remark}
\begin{table}[htbp]
\centering
\begin{tabular}{c c c c c c c c c}

\hline  
\textbf{ Mode} & $\Omega_{q,1}$ & $\Omega_{q,2}$ & $\Omega_{q,3}$ & $\Omega_{q,4}$ & $\Omega_{q,5}$ & $\Omega_{q,6}$ & $\Omega_{q,7}$\\[0.2cm]
\hline
$q=2$ & $2 \omega_1 $ & $\omega_2$ & $\square$  &  \\[0.2cm]
$q=3$ &$\omega_1 + \omega_2$ & $3 \omega_1 $ & $\square$  &  \\[0.2cm]
$q=4$ &$\omega_1 + \omega_3$ & $ 2 \omega_2$ & $2 \omega_1 + \omega_2 $  & $4 \omega_1 $  & $\square$  \\[0.2cm]
$q=5$ & $\omega_1 + \omega_4$ & $\omega_2 + \omega_3$ & $2 \omega_1 + \omega_3$ & $\omega_1 + 2 \omega_2 $ & $3 \omega_1 + \omega_2 $ &  $5 \omega_1$  &   $\square$\\[0.2cm]
$q=6$ & $\omega_1 + \omega_5$ & $\omega_2 + \omega_4$ & $2 \omega_1 + \omega_4$ & $3\omega_{2}$ & $3 \omega_1 + \omega_3$ & $2 \omega_1 + 2 \omega_2 $ & $\ldots$ 
\\[0.2cm]
\hline
\end{tabular}
\caption{ Table of frequencies linearly resonant with $\omega_q $, for $q=2, \ldots, 6$, 
ordered by their proximity to $\omega_q $, for each $q=2, \ldots, 6$.  }
\label{table1}
\end{table}
\begin{figure}
\includegraphics[width=0.8\linewidth]{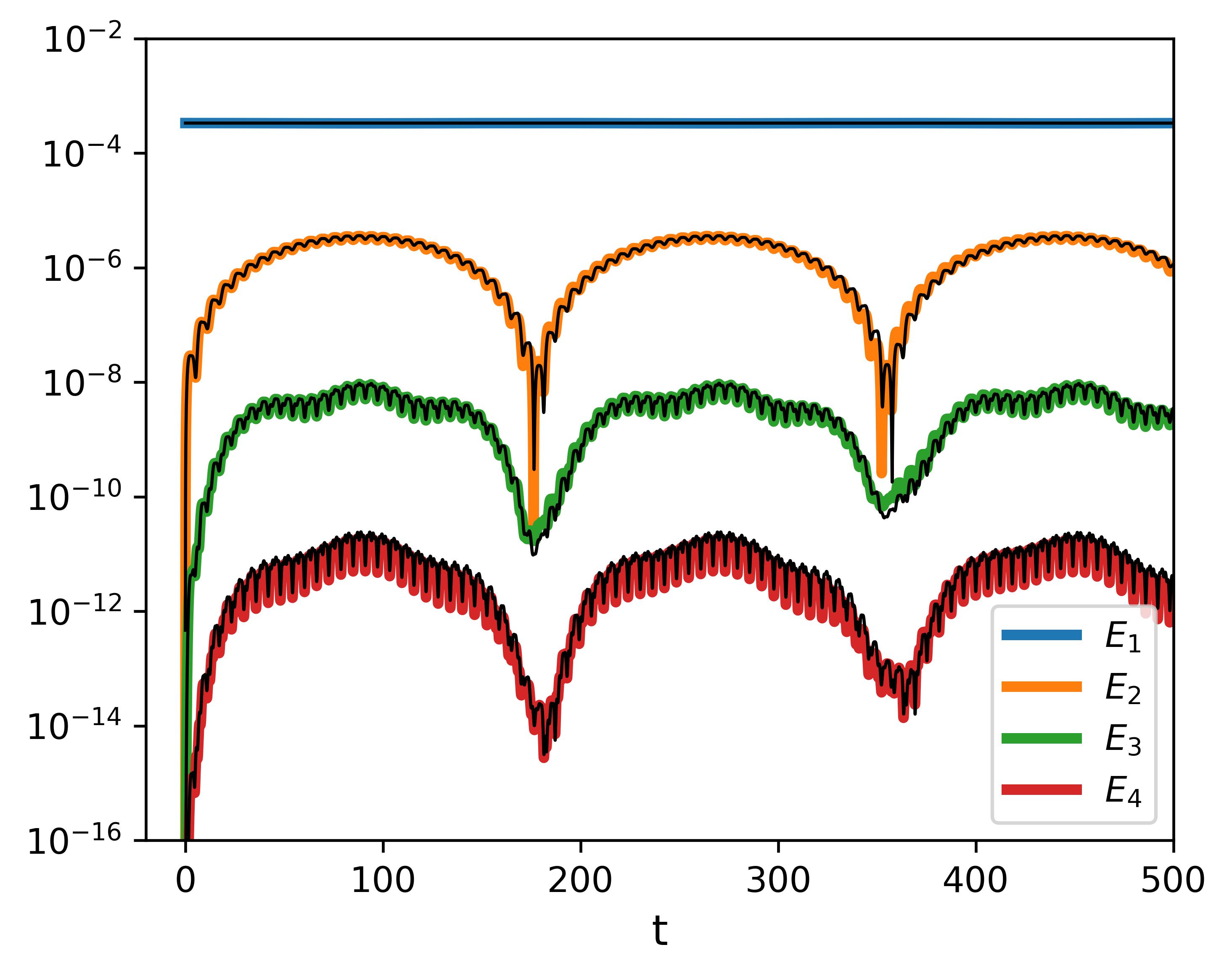}
\centering
    \caption{The energies of normal modes $E_q(t)$, $q=1,\ldots,4$ for $N=6$ and $Q_1(0) = 0.05$. The coloured thick lines represent the energies of the numerical solutions of the Toda model \eqref{B1a} and the black lines the energies derived from the exact solutions \eqref{Q1an}, \eqref{Q2an}, \eqref{Q3an} and \eqref{Q4an} of the solvable system (\ref{recurrence}).}
    \label{fig: energies of normal modes}
\end{figure}

In Table \ref{table1}, we rank the frequencies within  $\mathcal{D}_q $ according to their proximity to $\omega_q$, denoting them by $\Omega_{q,1}, \Omega_{q,2}, \ldots$ All cases that appear in Table \ref{table1} are 
three--wave interactions of the form $q = k_1 q_1 + k_2 q_2$, $k_{1,2}>0$, with the triplets closest to resonance being those predicted by Lemma \ref{st: lemma about best resonance}, that minimise denominators of the form $\omega^2_q - (\omega_1 + \omega_{q-1})^2$ in \eqref{general_sol}. Table \ref{table1} does not imply that the coefficients of these trigonometric terms in equation \eqref{general_sol} are the largest. This problem is discussed in  subsection \ref{sec: magnitudes}. 
\subsection{Toda's solutions in the harmonic limit}
\label{sec:Toda's solutions in the harmonic limit}
We recall that the system
(\ref{recurrence}) is a truncation for both the Toda and the FPUT-$\alpha$ models. It is exactly solvable and represents each model's leading order terms when only $Q_1(0) \ne 0$. From the second equation in (\ref{recurrence}) one directly derives 
\begin{align}\label{Q2an}
Q_2(t)&= B_0 \left( B_1 \cos(2 \omega_1t)
+ \left(  B_2 - B_1 \right) \cos(\omega_2t) - B_2 \right)  \nonumber\\
 B_1&= \frac{1}{4\omega_1^2-\omega_2^2}, \ \ \ \ B_2 = \frac{1}{\omega_2^2},
\quad
\end{align}
\begin{figure}
    \centering
\noindent
\includegraphics[width=1\linewidth]{ 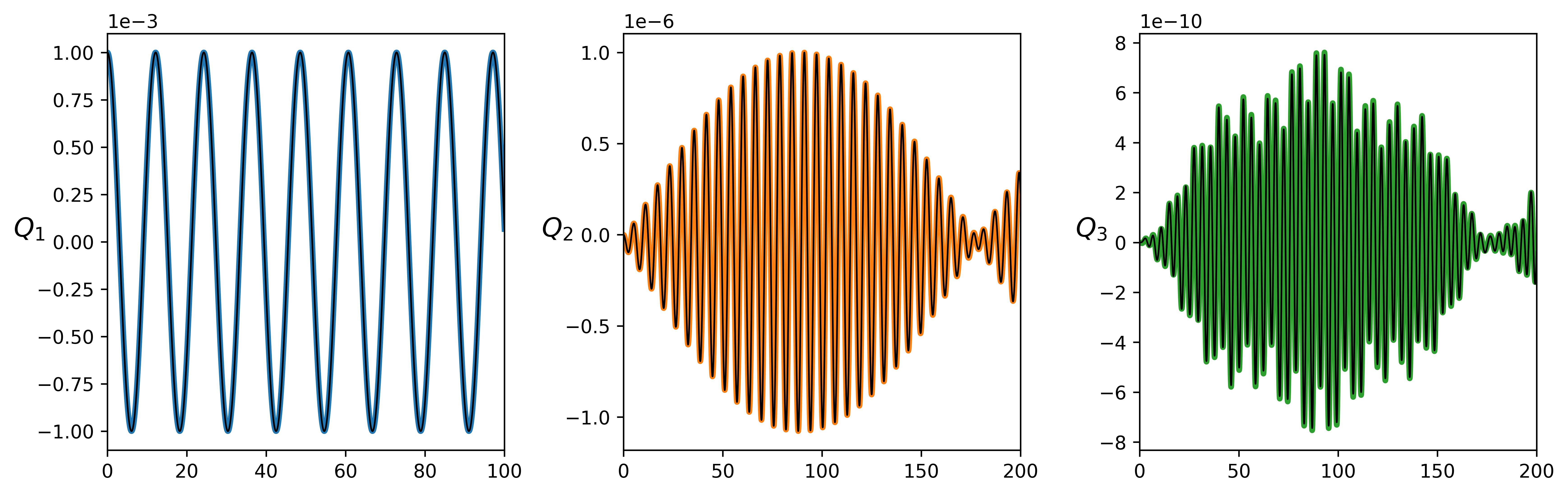} \\
\noindent
\includegraphics[width=1\linewidth]
{ 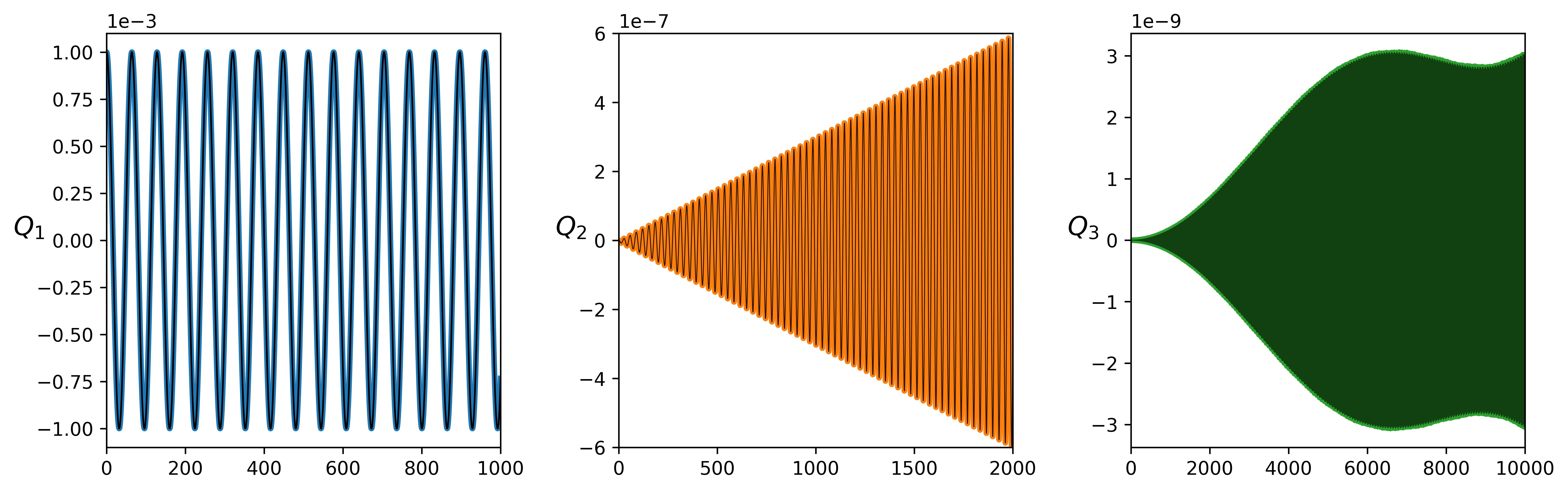}
\caption{ Numerical solutions of the Toda system (\ref{B1a}) for $Q_q(t)$, $q=1,2,3$, after exciting the first normal mode with amplitude $A=Q_1(0)=10^{-3}$. Black lines represent the analytic solutions (\ref{Q1an}), (\ref{Q2an}) and (\ref{Q3an}) of the solvable system (\ref{recurrence}).
Upper panels:  $N=6$. 
Lower panels: $N=32$.
\label{n=6case}}
\end{figure}
where $B_0= \frac{\omega_1^2 \omega_2 A^2}{2\sqrt{2N}}$ is the scaling factor according to the initial amplitude $A$ and system size $N$.
Subsequently, it yields that
\begin{align} \label{Q3an}
Q_3(t) &=
 C_1 \cos(\omega_3t) + C_2 \cos(\omega_1t) + C_3 \cos(3\omega_1t) + C_4 \cos\left((\omega_1 + \omega_2)t \right)  
+ C_5 \cos\left((\omega_1 - \omega_2)t \right)  \\
C_1 & = - (C_2 + C_3+ C_4 +C_5), 
 C_2 = C_0\frac{2B_2-B_1}{\omega_3^2 - \omega_1^2}, C_3 = - C_0\frac{B_1}{\omega_3^2 - 9 \omega_1^2}, C_4  = C_0 \frac{B_1-B_2}{\omega_3^2 - (\omega_1 + \omega_2)^2},
\nonumber \\
C_5 & = C_0\frac{B_1-B_2}{\omega_3^2 - (\omega_1 - \omega_2)^2} , \nonumber
\quad
\end{align}
where $C_0 = \frac{\omega_1^3 \omega_2^2 \omega_3 A^3}{4N} $. Furthermore, 
\begin{align} \label{Q4an}
& Q_4(t) = D_1+ D_2 \cos\left( (2\omega_1 + \omega_2)t\right) + D_3 \cos\left(4\omega_1t\right)  + D_4\cos(2\omega_2t) + D_5\cos{\left(( \omega_1 + \omega_3) t\right)} \nonumber\\
&
+ D_6\cos{\left(( \omega_1 - \omega_3) t\right)} + D_7 \cos{\left(( 2 \omega_1 - \omega_2) t\right)} + D_8\cos{\left(\omega_4 t \right)}+ D_9\cos{\left(\omega_2 t \right)}  + D_{10}\cos{\left(2 \omega_1 t\right)},  \nonumber \\ 
\end{align}
where the coefficients with the highest amplitudes are 
\begin{small}
\begin{equation}
    \begin{split}
        \label{DQ4an}
     D_1&= \frac{D_0}{\omega_4
     }  \Bigg(\frac{4 \omega_3^2(2 B_2- B_1)}{\omega_1^2-\omega_3^2}+\omega_2^2(2 B_1 B_2 -2 B_1^2 -3 B_2^2 )\Bigg)\\
     D_2&=-D_0\frac{2 \omega_4 (B_1-B_2) \left(B_1 \omega_2^2 \left((\omega_1+\omega_2)^2-\omega_3^2\right)+2 \omega_3^2\right) }{\left(\omega_3^2-(\omega_1+\omega_2)^2\right)\left(\omega_4^2-(2 \omega_1+\omega_2)^2\right)} 
     \\
     D_3&= D_0 \frac{B_1 \omega_4 \left(B_1 \omega_2^2 \left(9 \omega_1^2-\omega_3^2\right)+4 \omega_3^2\right)}{\left(\omega_3^2-9 \omega_1^2\right) \left(\omega_4^2-16 \omega_1^2\right)} \\
     D_4 &=-D_0\frac{\omega_2^2 \omega_4 (B_1-B_2)^2 }{\omega_4^2-4 \omega_2^2} 
     \\
     D_5 &=-D_0 \frac{8 \omega_3^2 \omega_4 \left(B_{1} \left(4 \omega_1^2-\omega_2^2\right) \left(\omega_1^4-\omega_3^2 \left(2 \omega_1^2+\omega_2^2\right)+5 \omega_1^2 \omega_2^2+\omega_3^4\right)+ B_{2} \omega_2^2 \left(9 \omega_1^2-\omega_3^2\right) \left(-3 \omega_1^2+\omega_2^2-\omega_3^2\right)\right)}{\left(9 \omega_1^4-10 \omega_1^2 \omega_3^2+\omega_3^4\right) \left(\omega_3^2-(\omega_1-\omega_2)^2\right) \left(\omega_3^2-(\omega_1+\omega_2)^2\right) (\omega_4^2 - (\omega_1 + \omega_3)^2)} \\
     & = \frac{\omega_1 \omega_3 \omega_4}{\sqrt{2N}\left( \omega_4^2 - (\omega_1 + \omega_3)^2 \right)  } A C_1 ,
    \end{split}
\end{equation}
\end{small}
with scaling factor $D_0 =\frac{A^4 \omega_1^4 \omega_2^2}{8  \sqrt{2 N}^3}$.
Proceeding with the derivation of closed form solutions for higher modes is a rather challenging task. 

\subsubsection{Two numerical examples}
In the upper panels of Fig.\ref{n=6case}, we plot
the numerical solutions obtained from the Toda Hamiltonian (\ref{B1a}) for $N=6$, while in the lower panels we plot those for $N=32$. In both cases, the first normal mode is excited with amplitude $A=Q_1(0)=10^{-3}$. In particular, we compare the normal mode solutions $Q_q(t), q=1,2,3$   with the exact solutions (\ref{Q1an}), (\ref{Q2an}) and (\ref{Q3an}) derived from the solvable system  (\ref{recurrence}). The remarkable agreement between the solutions $Q_q(t), q=1,2,3$ of the Toda system and its integrable 
truncation confirms that \eqref{recurrence} accurately describes Toda's harmonic limit. 

 Using the expressions (\ref{Q2an})--(\ref{DQ4an}), we determine the energy spectrum $E_q(t)$ for this approximation, which we then compare with the Toda's numerically derived energy spectrum. In Fig. \ref{fig: energies of normal modes}, we examine the case of a slightly higher amplitude value, $A=0.05$ for the Toda system with $N=6$. 
As it is already known \cite{Shepelyansky, Flach2005, Flach2006, Penati, Ponno2011}, 
$E_q$ are exponentially localised in normal mode space. 
In fact,  (\ref{Q2an})--(\ref{DQ4an}) correspond to the leading order approximations of the Poincar\'e--Lindstedt (PL) method applied to the FPUT--$\alpha$ model \cite{Flach2005, Flach2006}.

The excellent agreement between the two energy spectra (Toda's numerical and simplified analytical) shown in Fig. \ref{fig: energies of normal modes} is expected to deteriorate as the energy gradually increases, where the excluded upper triangle interactions $Q_i Q_{q+i}$ terms become non-negligible and stronger resonance effects start to appear. At this stage, the
PL method is known to be a more efficient framework for describing the system's dynamics,   
introducing frequency corrections. 
However, at moderate energies,  where the PL series diverges \cite{Christ2010, Christ2013},  we lack estimates of the solutions and their frequencies in normal mode space for both the Toda or FPUT--$\alpha$ models.

\subsection{Magnitudes of amplitudes}\label{sec: magnitudes}

Section \ref{sec:Toda's solutions in the harmonic limit} hints at the fact that the general solutions of \eqref{recurrence} have a manageable (albeit complicated) explicit form. In this section, we will consider asymptotics of the coefficients of {\bf low} modes $q$ (i.e. with $q<<N$).

Consider the equations \eqref{recurrence}. We will build up the asymptotic estimates for the  $q$th mode inductively. In the spirit of the previous section, we assume that for all $Q_n$ with $n<q$ we have
\begin{equation}
Q_n = \sum\limits_{\pm k_i\omega_{q_i}\in\mathcal{D}_n} B^{(n)}_{\sum\limits_i \pm k_i\omega_{q_i}}\cos\left(\sum_i\pm k_i\omega_{q_i}t\right),
\end{equation}
where $ B^{(n)}_{\sum\limits_i \pm k_i\omega_{q_i}}$ is the amplitude corresponding to the frequency $ \sum\limits_i \pm k_i\omega_{q_i}\in\mathcal{D}_n$ of the mode $n$. We change the notation from  \eqref{general_sol} in order to highlight in a compact form the correspondence between frequencies and amplitudes. Therefore, the right hand side of the equation \eqref{recurrence}, after expanding the cosines, for a particular summand $q = \alpha+\beta$ will have amplitudes of the form
\[
\frac{\omega_q \omega_{\alpha} \omega_{\beta}}{\sqrt{2N}}B^{(\alpha)}_{\sum\limits_i\pm k_i \omega_{\alpha_i}} B^{(\beta)}_{\sum\limits_j\pm l_j \omega_{\beta_j}} 
\]
with $\sum\limits_i\pm k_i\omega_{\alpha_i}\in\mathcal{D}_{\alpha}$ and $\sum\limits_j \pm l_j\omega_{\beta_j}\in\mathcal{D}_{\beta}$.

\begin{figure}[H]
    \centering \noindent
    \includegraphics[width = 0.75\linewidth]{ 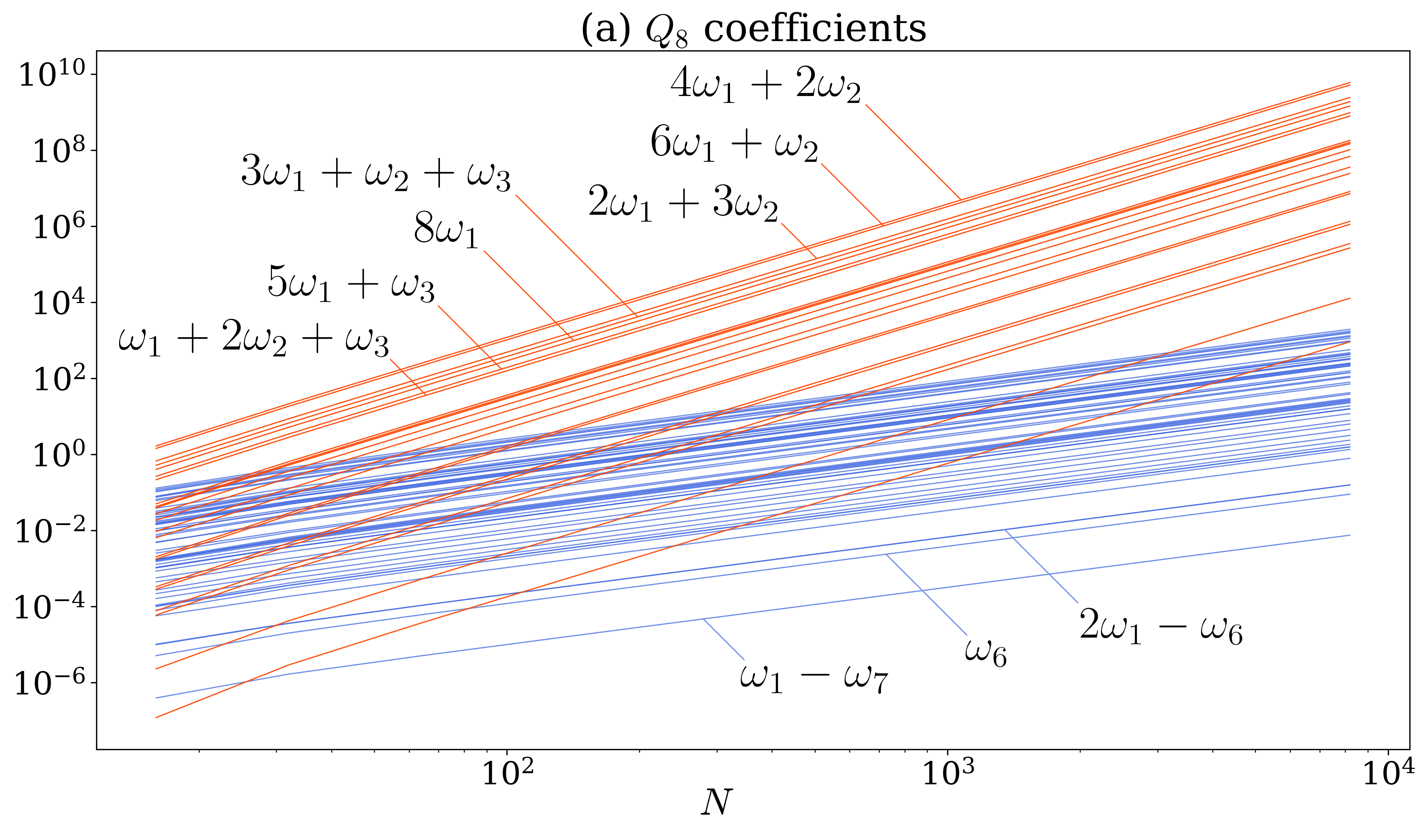}\\
    \includegraphics[width = 0.85\linewidth]{ 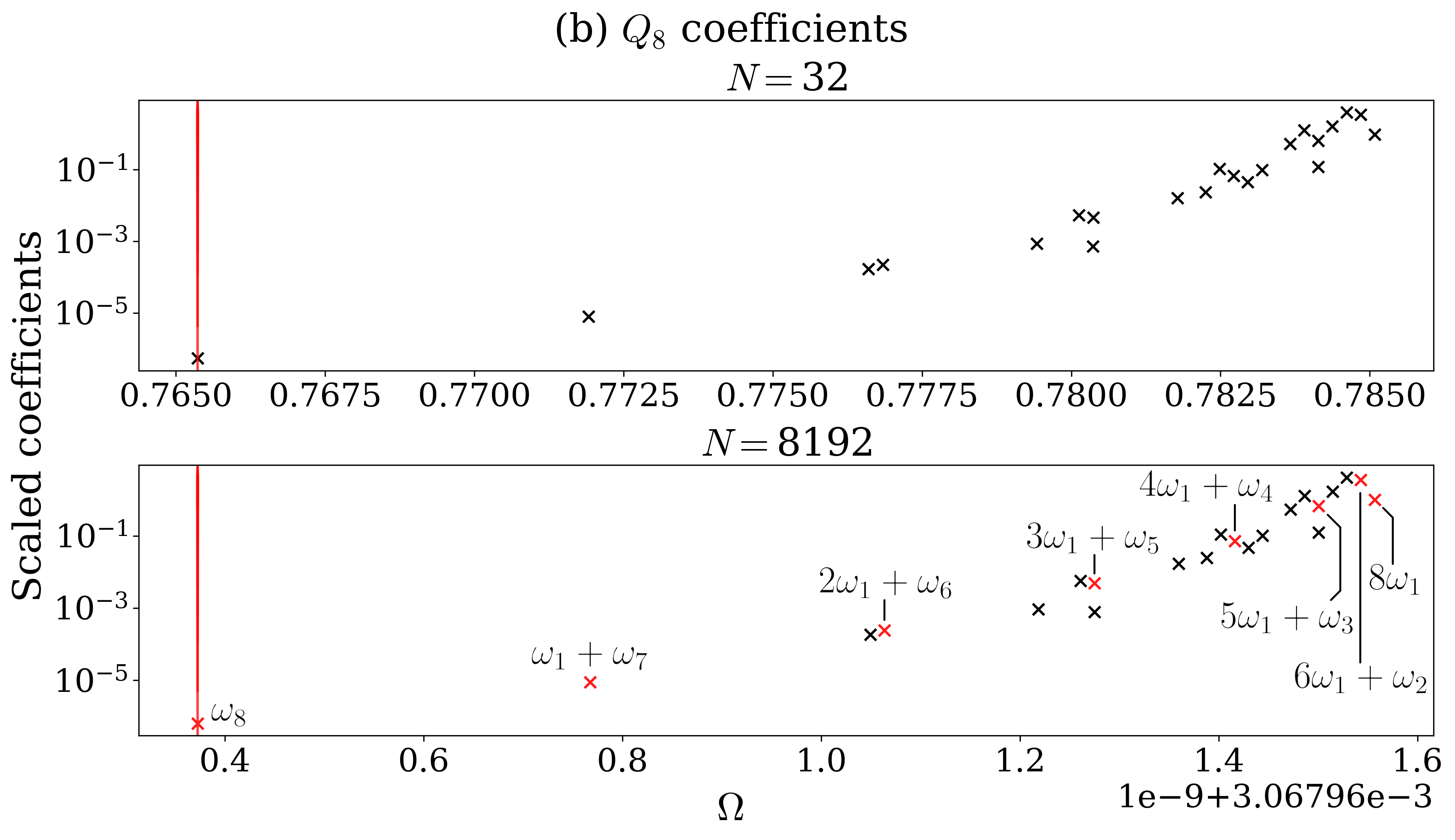}
    \caption{(a) Magnitudes of frequency coefficients in $Q_{8}$ for the truncated system \ref{recurrence} plotted against $N$ ranging from $N=8$ to $N=8192$. Magnitudes of linearly-resonant frequency coefficients in $Q_{8}$ plotted in red, while non-resonant frequency coefficients are plotted in blue. The eight frequencies with the greatest magnitudes ($4\omega_{1} + 2\omega_{2}$, $6\omega_{1} + \omega_{2}$, $2\omega_{1} + 3\omega_{2}$, ...) and the three frequencies with the least magnitudes ($\omega_{1} - \omega_{7}$, $\omega_{6}$, and $2\omega_{1} - \omega_{6}$) are labelled. (b) Scaled values of magnitudes of frequency coefficients in $Q_{8}$ for $N=32$ and $N=8192$ plotted against the value of the frequencies. Coefficients of the frequencies of the form $k\omega_{1} + \omega_{8-k}$ for $k = 0, 1, \dots, 8$ have been marked in red and labelled. Magnitudes of coefficients have been scaled by $(\sqrt{N/2} / \pi)^{1-q} \propto N^{-\frac{1}{2}(q-1)}$ to remove dependence on $N$ while maintaining the coefficient hierarchy within a mode $q$. The frequency $\omega_{8}$ has also been marked by a red vertical line.}
    \label{fig:Q8_hierarchy}
\end{figure}

Hence, particular summands $(\alpha, \beta)$ in the solution for $Q_q$ will have coefficients of the form 
{\textcolor{black}{
\begin{equation}
\label{eq:coefficients}
\frac{1}{\sqrt{2N}}\frac{\omega_q \omega_{\alpha} \omega_{\beta}  }{\omega_q^2-(\sum\limits_i\pm k_i \omega_{\alpha_i}\pm\sum\limits_j\pm l_j \omega_{\beta_j} )^2} B^{(\alpha)}_{\sum\limits_i\pm k_i \omega_{\alpha_i}} B^{(\beta)}_{\sum\limits_j\pm l_j \omega_{\beta_j}} 
\end{equation} }
multiplying the corresponding cosines.

From the Taylor expansions of the prefactor of \eqref{eq:coefficients} of the form  
   \begin{equation}
   \label{eq:coeff asymptotes induction step}
   \frac{1}{\sqrt{N}}\frac{\omega_q}{\omega_q^2-(\sum\limits_i\pm k_i \omega_{\alpha_i})^2} \propto\begin{cases}
       N^{5 / 2} \ \text{if } \omega_q\ \text{ is linearly resonant to }\  \sum\limits_i k_i \omega_{\alpha_i}  \\
       N^{1/2}\  \text{ if it isn't linearly resonant to } \ \sum\pm k_i\omega_{\alpha_i}\end{cases}
\end{equation}
we obtain its asymptotic dependence on $N$ in each case.  
This guides us towards an important observation. For low modes, the fastest growing coefficients are the linearly resonant ones: if we ``break down" the coefficients $B^{(i)}_{\sum\limits_i\pm k_i\omega_{\alpha_i}}$ into products of coefficients of lower modes, a linear resonance must occur at every previous step of the process, otherwise we lose at least two powers of $N$.

 For example, the two frequencies $\omega_1 + \omega_2$ and $\omega_2-\omega_1$ in $\mathcal{D}_3$ both share the same coefficient  $B^{(1)}_{\omega_1}B^{(2)}_{\omega_2}$; however, the prefactor $\frac{1}{\omega_3^2-(\omega_1+\omega_2)^2}$ after integration is significantly smaller than the prefactor  $\frac{1}{\omega_3^2-(\omega_2-\omega_1)^2}$. 

The same logic can be applied to frequencies that are more complex: say, the cosine of the  frequency $\omega_1 + 2\omega_2 + \omega_3\in\mathcal{D}_8$ will have a coefficient of the form 
\[
\frac{1}{\sqrt{2N}}\frac{\omega_8}{\omega_8^2-(\omega_1+2\omega_2+\omega_3)^2}\left(\omega_1 \omega_7 B^{(1)}_{\omega_1}B^{(7)}_{2\omega_2+\omega_3} + \omega_3\omega_5 B^{(3)}_{\omega_3}B^{(5)}_{2\omega_2 + \omega_1} + \ldots\right),
\]
in which one of the summands, $B^{(1)}_{\omega_1}B^{(7)}_{2\omega_2 + \omega_3}$, can be represented as
\[
B^{(1)}_{\omega_1}\frac{1}{\sqrt{2N}}\frac{\omega_7}{\omega_7^2  - (2\omega_2 + \omega_3)^2}\left(\omega_4\omega_3B^{(4)}
_{2\omega_2}B^{(3)}_{\omega_3} + 2\omega_2\omega_5 B^{(2)}_{\omega_2} B^{(5)}_{\omega_3+\omega_2}\right).
\]
By recursively 
 breaking the sum of the frequencies down to its elementary components $\omega_{\alpha_i}$, we get a product of $B^{(\alpha_i)}_{\omega_{\alpha_i}}$ multiplied by a number of terms of the form  \eqref{eq:coeff asymptotes induction step}.
 The product of $B^{(\alpha_i)}_{\omega_{\alpha_i}}$  only depends on the $\omega_{\alpha_i}$ that make up the original frequency and are independent of the choice of signs in front of $k_i$. The latter defines how large the amplitude is through linear resonances. Therefore, in order to achieve the largest amplitude, we cannot miss a single linear 
 resonance: this is synonymous with all $k_i$ having a positive sign.

\begin{lemma}
\label{st: lemma about asymptotics}
Let $Q_1(0) = A$. Then the largest coefficient of $Q_q$ will correspond to a linearly resonant frequency and grow asymptotically as $A^qN^{\frac12(q-1)}$. 
\end{lemma}
\begin{proof}
We demonstrate this statement by induction. For $Q_1$ the asymptotic growth will be $B^{(1)}_{\omega_1}\propto A N^0$. From the equation \eqref{Q2an} it can be seen that
\[
B^{(2)}_{2\omega_1} = \frac{\omega_1^2  A^2}{2\sqrt{2N}}\frac{\omega_2}{4\omega_1^2-\omega_2^2}
\propto A^2 N^{1/2}
\]
Note that this is exactly the coefficient of $2\omega_1$ which is $B_0B_1$. Now assume that the statement holds for all modes $Q_n$ with $2<n<q$. Then by the inductive assumption, for $Q_q$, based on the appropriately  modified right hand side of \eqref{recurrence}  coefficients at linearly resonant frequencies will be asymptotically equivalent to 
\[\frac{1}{\sqrt{N}}\frac{\omega_n\omega_{q-n}\omega_q}{\omega_q^2 - (\sum\limits_i k_i\omega_{q_i} + \sum\limits_j l_j\omega_{p_j})^2} N^{\frac12 (n-1)}N^{\frac12(q-n-1)}A^n A^{q-n},\]
where  $\sum\limits_i k_i\omega_{q_i}$ and $\sum\limits_j l_j\omega_{p_j}$ are linearly resonant combinations of frequencies belonging to $\mathcal{D}_n$ and $\mathcal{D}_{q-n}$ respectively. Since the frequency $\sum\limits_i k_i\omega_{q_i} + \sum\limits_j l_j\omega_{p_j}$ is linearly resonant for $\omega_q$, from the discussion above, we know that \[\frac{1}{\sqrt{N}}\frac{\omega_n\omega_{q-n}\omega_q}{\omega_q^2 - (\sum\limits_i k_i\omega_{q_i} + \sum\limits_j l_j\omega_{p_j})^2}\propto N^{\frac12} ,\] whence the lemma immediately follows.


\end{proof}
{\bf Example: } A particular case for the coefficients of Lemma \ref{st: lemma about asymptotics} is when the summands are of the form $q = (q-1) + 1$, with the same structure holding at all previous orders (e.g. $n = (n-1) + 1$ for all $n<q$).  We recursively obtain that the scaled with $\omega_q$ coefficient associated to the frequency $\omega_1 + \omega_{q-1}$ is 
\[ \omega_q B_{\omega_1 + \omega_{q-1}}^{(q)} = \frac{A^q \omega_1^q}{\sqrt{2N}^{q-1}   } \prod_{n=2}^q \frac{\omega_n ^2}{\omega_n^2 - (\omega_1 + \omega_{n-1})^2 } \propto E_1   \left(\frac{E_1  N^3}{ \pi^4 }\right)^{(q-1)/2}  \] 
which is in agreement with the $q$--breathers, when $E_1 = A^2 \omega^2_1 /2$, and can yield the energy scaling $E_q \approx \omega^2_q \left( B_{\omega_1 + \omega_{q-1}}^{(q)} \right)^2 \propto E_1 \left(\frac{E_1  N^3}{ \pi^4 }\right)^{q-1}$.

{\textcolor{black}{
\begin{remark}
  There appear to exist two types of growth rates for  coefficients of $Q_q$:  $N^{\frac12(q-1)}$ and $N^{\frac12(q-1)-2}$.
\end{remark}}}

Figure \ref{fig:Q8_hierarchy} illustrates this point: the growth rates of the coefficients separate into  two groups of parallel lines. The linearly resonant frequencies occupy the top band while the rest   lie in the lower band. 
This phenomenon can be explained by the following: whatever the form of some non-linearly resonant to $q$ frequency $\sum\limits_i \pm k_i\omega_{q_i}\in \mathcal{D}_q$ is,  one can calculate its coefficient $B^{(q)}_{\sum\limits_i k_i\omega_{q_i}}$ recursively in a way that makes it obvious that we lose only one resonance (i.e. only two powers of $N$).

For example, in the expression for $Q_8$ the frequency $\omega_2+\omega_4$ can be represented as a difference between $\omega_1+\omega_2+\omega_4$ from $\mathcal{D}_7$ and $\omega_1\in\mathcal{D}_1$, both of which are linearly resonant. Analogously, $\omega_4-\omega_2$ can be expressed as $\omega_4+\omega_1 - (\omega_2 + \omega_1)$ with $\omega_2 + \omega_1\in\mathcal{D}_3$ and $\omega_4+\omega_1\in\mathcal{D}_5$.


\begin{table}[htbp]
\centering
\begin{tabular}{c c c c c c c c c}

\hline  
\textbf{Mode} & $\Omega_{q,1}$ & $\Omega_{q,2}$ & $\Omega_{q,3}$ & $\Omega_{q,4}$ & $\Omega_{q,5}$ & $\Omega_{q,6}$ & $\Omega_{q,7}$\\[0.2cm]
\hline

$q=2$ & $2\omega_{1}$ & $\omega_{2}$ & $\square$ \\[0.2cm]
$q=3$ & $\omega_{1} + \omega_{2}$ & $3\omega_{1}$ & $\omega_{3}$ & $\square$ \\[0.2cm]
$q=4$ & $2\omega_{1} + \omega_{2}$ & $4\omega_{1}$ & $2\omega_{2}$ & $\omega_{1} + \omega_{3}$ & $\omega_{4}$ & $\square$ \\[0.2cm]
$q=5$ & $3\omega_{1} + \omega_{2}$ & $\omega_{1} + 2\omega_{2}$ & $5\omega_{1}$ & $2\omega_{1} + \omega_{3}$ & $\omega_{2} + \omega_{3}$ & $\omega_{1} + \omega_{4}$ & $\omega_{5}$ & $\square$ \\[0.2cm]
$q=6$ & $4\omega_{1} + \omega_{2}$ & $2\omega_{1} + 2\omega_{2}$ & $6\omega_{1}$ & $\omega_{1} + \omega_{2} + \omega_{3}$ & $3\omega_{1} + \omega_{3}$ & $3\omega_{2}$ & $2\omega_{1} + \omega_{4}$ & $\ldots$
\\[0.2cm]
\hline
\end{tabular}
\caption{Table showing the hierarchy of linearly resonant frequencies for each $q = 2, \dots, 6$, ordered by the magnitude of their scaled coefficient for $N=2^{13}$. The ordering remains consistent for $N = 2^{3}, 2^{4}, \dots, 2^{13}$. Magnitudes of coefficients are calculated by multiplying the frequency's coefficient in mode $Q_{q}$ by $(\sqrt{N/2} / \pi)^{1-q}$ to remove dependency on $N$.}
\label{table2}
\end{table}



Another interesting observation showcased in Figure \ref{fig:Q8_hierarchy} is that the hierarchy of coefficient magnitudes for linearly resonant frequencies does not necessarily align with that of the denominator magnitudes. Instead, the coefficient magnitudes tend to increase as the frequency becomes further from $\omega_{q}$. For example, despite $\omega_{1} + \omega_{q-1}$ being the best approximation of $\omega_{q}$ as stated in Lemma \ref{st: lemma about best resonance}, these such approximations lie on the weaker end of the hierarchy for $q \geq 4$ in Table \ref{table2}. It can also be seen in Table \ref{table2} that the most dominant frequency takes the form $(q-2)\omega_{1} + \omega_{2}$ for $3\leq q\leq6$, while the lower panel in Figure \ref{fig:Q8_hierarchy} shows that $6\omega_{1} + \omega_{2}$ is beaten in magnitude by $4\omega_{1} + 2\omega_{2}$. Further to this, every linearly resonant frequency in mode $q$ that is not $\omega_{q}$ lies above $\omega_{q}$ in the hierarchy, persisting through $q\leq8$ at least.

Another speculation of note is that the  dominant linearly resonant frequencies appear to consist exclusively of frequencies of small modes, with frequencies of nearby modes appearing towards the weaker end of the linearly resonant frequency coefficients. This property is best observed in the hierarchies of higher modes, such as for $q=6$ in Table \ref{table2} or for $q=8$ in the top panel of Figure \ref{fig:Q8_hierarchy}, in which the three most dominant frequencies are constructed only from $\omega_{1}$ and $\omega_{2}$.
 
\section{Moderate energy regime \label{HEn=6}}
At moderate energies, the expressions for $Q_q(t)$, $q=1,2,3$, such as (\ref{Q2an})--(\ref{Q4an}) lose precision for the Toda system. This is not only due to the higher order terms in the full form of the equations \eqref{eq: equations1}, but also at a quadratic level there are additional non-negligible terms of the form $Q_i Q_{q+i}$ (upper triangle interactions). 
Hence, the problem to study the Toda frequencies is twofold: on one hand,  non-negligible terms introduce additional frequencies into the approximated solutions (\ref{Q2an})--(\ref{Q4an}), and on the other hand, the set of frequencies within $\mathcal{D}_q$ associated with the solvable system \eqref{recurrence} now contains frequencies that have drifted away from their harmonic values. These factors give rise to a rather complex, albeit integrable, problem. 

In this section, numerically study the normal mode solutions $Q_q$ and derive its most dominant frequencies (near-resonant) that satisfactorily describe the solution of the system, together with their amplitudes.  We use a standard FFT method, for a variable number of peaks that ranges from 5 to 35. Relative errors remain below $1 \% $ for amplitudes $A<1$, stay below $5 \%$ for moderate amplitudes $A<3.5$ and increase to $ 15 \%$ for higher amplitudes  $A>4$. 

\begin{figure}
    \centering
\noindent
\includegraphics[width=1\linewidth]{ 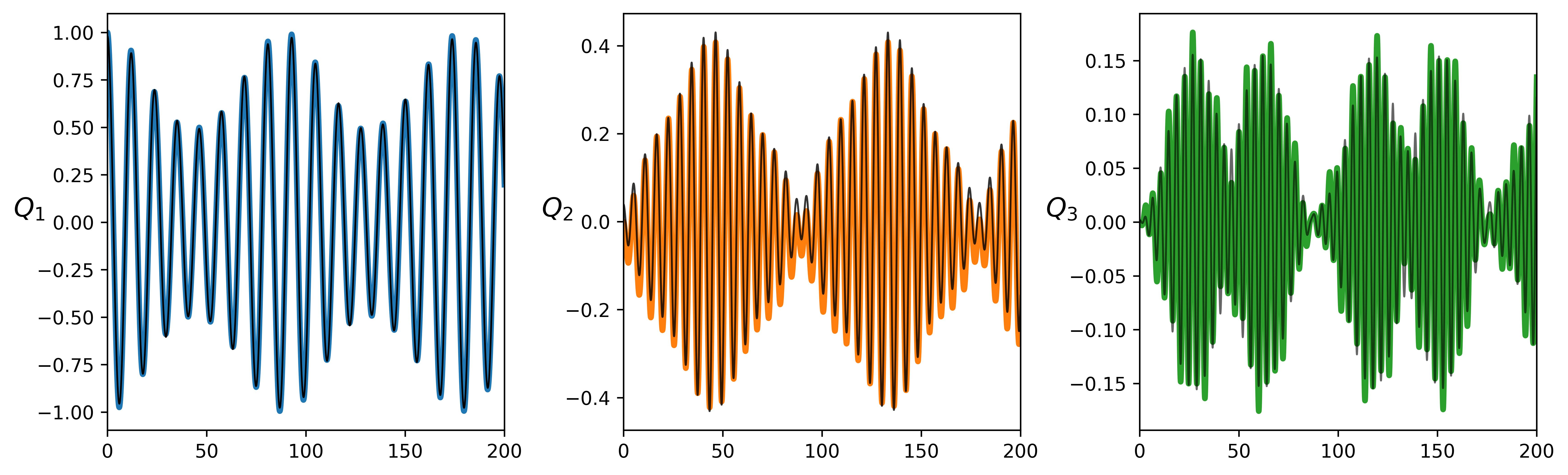}\\
\includegraphics[width=1\linewidth]{ 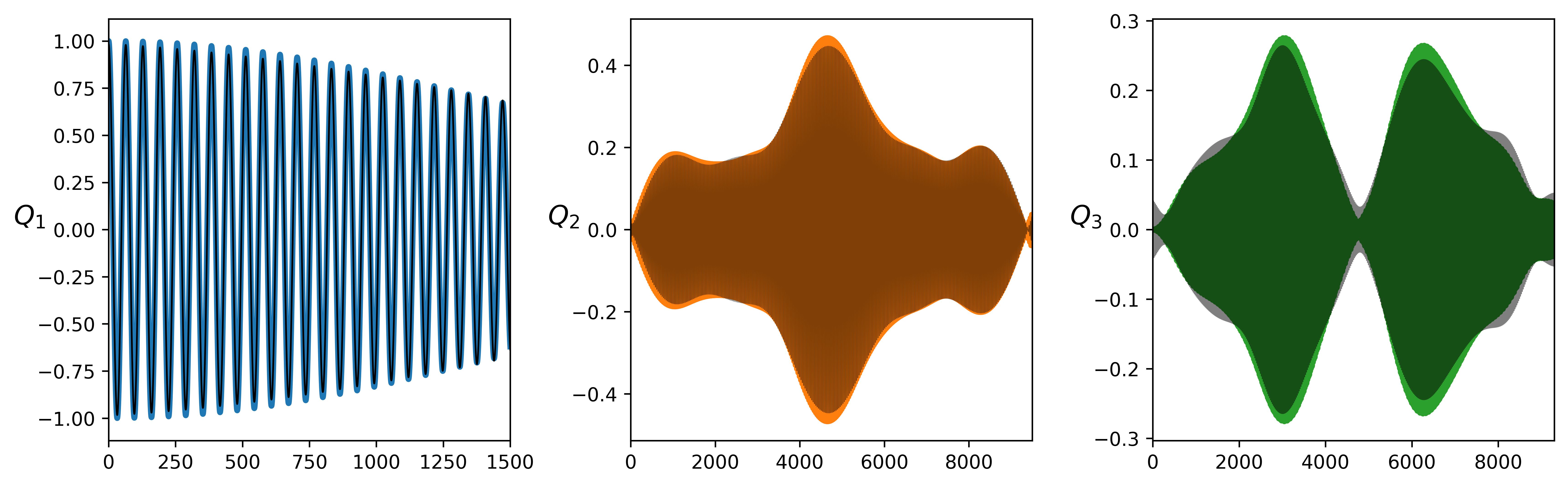}
\caption{ Numerical solution of the Toda system (\ref{B1a}) for $Q_q(t)$, $q=1,2,3$, shown in colour after exciting $q=1$ with amplitude $A=1$.  
The black curves represent the reconstruction   
of the solutions using as $n_{eff} =3, 4$ and 6 frequency approximations for $Q_1, Q_2, Q_3$, respectively.
Upper panels: $N=6$.  
Lower panels: $N=32$. 
\label{n=32case}}
\end{figure} 
In Fig.\ref{n=32case}, we plot the numerical solution of the modes  
$Q_q(t)$, $q=1,2,3$ (in colour) when  $A=1$ for $N=6$ (upper panels) and $N=32$ (lower panels), using the Toda system \eqref{B1a}. In the example of 
Fig.\ref{n=32case} we reconstruct the Fourier solutions from the data derived by the FFT  method using only a minimum effective number of frequencies $n_{eff}$ that varies between 3 to 6.
The reconstructed approximations 
are represented in Fig.\ref{n=32case} by the black lines. In particular, for $Q_1(t)$ three frequencies fit relatively well the numerical solution for the first Toda mode, for $Q_2(t)$ the number of effective frequencies increases to four and for $Q_3(t)$ increases further  to six.
We note here that the full fit of these solutions using the complete set of derived frequencies provides a better agreement than the approximated one of 
Fig.\ref{n=32case}, but this is the scope of the next subsection. 

\begin{figure}
    \centering
    \includegraphics[width=0.7\linewidth]{ 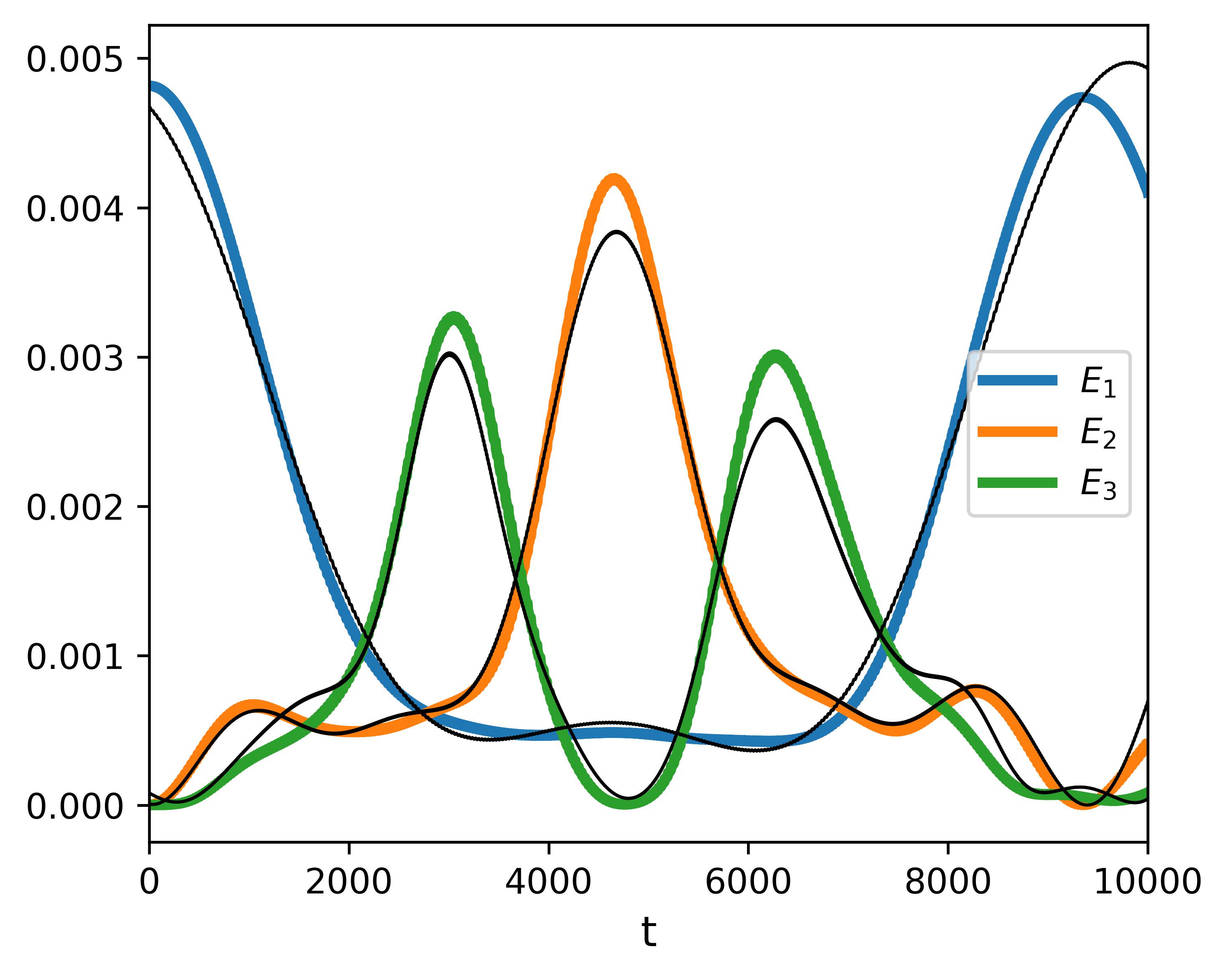}
        \caption{The evolution of the energies of the first three normal modes of \eqref{B1a} for $N=32$ (in colour), corresponding to the solutions in the lower panels of Fig.\ref{n=32case}. The black curves represent the reconstructed energies obtained from the approximating   
the solutions with only $n_{eff} =3, 4$ and 6 dominant frequencies
for  $E_1, E_2, E_3$, 
respectively. 
        \label{n=32energies}}
\end{figure}

Under these frequency approximations, we can satisfactorily reproduce the energy recurrences of the corresponding modes, that appear when $A>0.5$ in $N=32$ case. Fig. \ref{n=32energies} compares the numerically derived harmonic energies from $Q_q$ in the lower panels of Fig. \ref{n=32case} for the first three modes (in corresponding colours), with the truncated frequency approximation $n_{eff}$ represented by the black lines. These energy recurrences differ to those of FPUT--$\alpha$ `by the thickness of a line' \cite{Ferguson}.

\subsection{Frequency analysis at moderate energies }
\label{sec:5.1}
In this subsection we  locate the  dominant  frequencies of Toda's solutions $Q_q$ and  associate them with the drifted harmonic frequencies. To identify these frequencies, it is convenient to start with $N=6$, and trace their variations as $A$ gradually increases. 
 
In this energy regime, the frequency spectrum consists of the drifted frequencies that yield from the harmonic linear combinations in  $\mathcal{D}_q$ of the solvable system \eqref{recurrence},  together with those generated  by the remaining quadratic  and  higher order terms. To give an illustration of this statement, below is shown the equations of motion for $N=6$, where the terms in black  represent those of the solvable system \eqref{recurrence},  and those highlighted in (red) colour correspond to the remaining quadratic terms that contribute to `new' frequencies:
\begin{align}
    \label{eq:quadratic6}
    \ddot{Q}_1 &= -\omega_1 \tQ_1 \textcolor{BrickRed}{- \frac{\omega_1}{\sqrt{3}}
    \Big( \tQ_1 \tQ_2 + \tQ_2 \tQ_3 +\tQ_3 \tQ_4 + \tQ_4 \tQ_5  \Big) + \ldots} \nonumber\\
       \ddot{Q}_2 &= -\omega_2 \tQ_2 - \frac{\omega_2}{2\sqrt{3}} \Big( \tQ_1^2 \textcolor{BrickRed}{+ 2
       \tQ_1 \tQ_3  +2 \tQ_2 \tQ_4 +2 \tQ_3 \tQ_5  - \tQ_5^2 \Big) + \ldots  }\nonumber\\
       \ddot{Q}_3 &= -\omega_3 \tQ_3-\frac{\omega_3}{\sqrt{3}} \Big(\tQ_1 \tQ_2 \textcolor{BrickRed}{+ \tQ_1 \tQ_4 +   \tQ_2 \tQ_5 - \tQ_4 \tQ_5   \Big) + \ldots } \\
        \ddot{Q}_4 &= -\omega_4 \tQ_4 -\frac{\omega_4}{2\sqrt{3}} \Big( \tQ_2^2 + 2 \tQ_1 \tQ_3 \textcolor{BrickRed}{+ 2 \tQ_1 \tQ_5  - 2 \tQ_3 \tQ_5 - \tQ_4^2 \Big) + \ldots } \nonumber\\
       \ddot{Q}_5 &= - \omega_5 \tQ_5 - \frac{\omega_5}{\sqrt{3}} 
       \Big(  \tQ_1 \tQ_4 + \tQ_2 \tQ_3 \textcolor{BrickRed}{ - \tQ_2 \tQ_5 - \tQ_3 \tQ_4 \Big) + \ldots } \nonumber
\end{align}
where we recall the notation $\tQ _n$ from \eqref{eq: tildes}, to avoid writing $\omega_n Q_n$ for every such term in the right hand side of the above system.
 
In a nutshell, the three left panels of Fig.\ref{fig: omega}  show the drift of the main frequencies of $Q_1(t), Q_2(t)$ and $Q_3(t)$, respectively, in terms of the initial amplitude $A=Q_1(0)$. The three right panels show the amplitudes corresponding to the frequencies of the left panels, in same colours. The dashed lines indicate the harmonic frequencies and their linear combinations, which have been used to identify their variations. Additional  methods have been employed to  verify this identification. In Fig. \ref{fig: omega123}(a) we extract the main frequencies $\Omega_1, \Omega_2, \Omega_3$  
and compare their linear combinations to any main frequency of the solutions (Fig. \ref{fig: omega123}(b)). For example, $\Omega_1$ is extracted from $Q_1$, 
 similarly $\Omega_2$ from $Q_2$, etc. Then any other frequency appearing in $Q_1, Q_2, Q_3$ to be identified as $a \Omega_1 + b \Omega_2$ has to depart from $a \omega_1 + b \omega_2$ and coincide with the linear combination of the originally derived   $\Omega_1, \Omega_2, \Omega_3$.

\textbf{Mode $q=1$:} when the first mode is initially excited the most dominant frequency is $\Omega_1(A)$, which traces back to $\omega_1$ in the harmonic limit. This leading frequency  increases quadratically with $A$ in the example of Fig. \ref{fig: omega} (a) for $N=6$.
Around $A\approx 0.2$, the frequency $\Omega_2(A) - \Omega_1(A)$ emerges  from its harmonic equivalent $\omega_2 - \omega_1$. This `new' entry arises primarily from the term $\tQ_ 1 \tQ_2$ in the first equation of motion of \eqref{eq:quadratic6}, which is the leading perturbation term to the solvable system \eqref{recurrence} (or to the black terms in  \eqref{eq:quadratic6}). 
Similarly, around $A\approx 0.8$ the frequency $\Omega_3(A) - \Omega_2(A)$ emerges primarily from the term $\tQ_ 2 \tQ_3$. The main three frequencies, $\Omega_1, \Omega_2 - \Omega_1, \Omega_3 - \Omega_2$, remain the most dominant ones with this ordering for all $A$ that have been examined. This is numerically demonstrated in Fig. \ref{fig: omega}(b), which shows the evolution of their amplitudes over the interval $A \in (0,5]$. 
When examining larger system sizes, e.g. $N=32$ in Fig. \ref{fig: omega123_32}(b), the three most dominant frequencies remain $\Omega_1, \Omega_2 - \Omega_1, $ and $\Omega_3 - \Omega_2$, in the same order of dominance. However, there are many additional frequencies that gradually appear as the initial drive $A$ increases.

 \textbf{Mode $q=2$:} Similarly to the  case of $q=1, N=6$, the strongest four frequencies  $2 \Omega_1, \Omega_2, 2\Omega_2 - 2\Omega_1, \Omega_3 - \Omega_1$, displayed in Fig. \ref{fig: omega}(c), originate from their harmonic counterparts $2 \omega_1, \omega_2, 2\omega_2 - 2\omega_1, \omega_3 - \omega_1$. The first two elements are identified in $\mathcal{D}_2$, since they arise from terms in the solvable system \eqref{recurrence} (or equivalently from the black terms in the second equation of \eqref{eq:quadratic6}).
 In particular, $2 \Omega_1$ primarily stems from $\tQ_1^2$, since $Q_1(t)$ is the leading order term in all equations.
 
 The frequency $\Omega_3 - \Omega_1$ originates primarily from  the term  $\tQ_ 1 \tQ_3$, the largest perturbation term to \eqref{recurrence}, while $2\Omega_2 - 2\Omega_1$ can derive from multiple terms of the `upper triangular' interactions of \eqref{eq:quadratic6} (terms in colour). The hierarchy of the frequencies in this case is subtle: by inspecting their amplitudes in Fig.  \ref{fig: omega}(d),  $2\Omega_2 - 2\Omega_1$ overtakes $\Omega_2$ at higher energies. Nevertheless, $2\Omega_1$ remains the leading frequency component describing $Q_2(t)$ at all examined energies.

\textbf{Mode $q=3$:} In this case, the most dominant four frequencies are $\Omega_1 + \Omega_2, 3 \Omega_1, 2\Omega_2 - \Omega_1, \Omega_3$, as shown in Fig. \ref{fig: omega}(e). The harmonic counterparts of the first two frequencies and $\Omega_3$ are also identified  in $\mathcal{D}_3$. It is interesting that even at high energies, the main frequencies of $Q_3(t)$  stem from the term $Q_1Q_2$, already appearing in the approximated solution \eqref{Q3an}.

The frequencies $\Omega_1, \Omega_2$ and $\Omega_3$
act as generators of the main frequencies appearing in the solutions of $Q_1(t)$, $Q_2(t)$ and $Q_3(t)$ for $N=6$,  
in the hierarchy appearing in Fig.\ref{fig: omega}. 
In Fig. \ref{fig: omega123}(a), we observe that these frequencies increase quadratically with $A$.
Moreover, as mentioned above, Fig. \ref{fig: omega123}(b) confirms the conjectured origin of the frequencies. In particular, it shows that the FFT extracted three dominant frequencies appearing in $Q_3$, namely $3 \Omega_1, \Omega_1 + \Omega_2$, and $2 \Omega_2 - \Omega_1$  are in perfect agreement with the linear combinations of the generators $\Omega_1$ and $\Omega_2$, obtained instead from $Q_1$ and $Q_2$, respectively. The same holds true beyond the specific example of Fig. \ref{fig: omega123}(b). 

We extend our study to the $N=32$ system by examining its solutions at low and high amplitude excitations, visualising the transition of particular linear combinations of frequencies from dormant to active in the trajectory. Fig. \ref{fig: omega123_32}(a) displays the frequency generators $\Omega_1, \Omega_2$ and $\Omega_3$, which have a milder  quadratical increase in terms of $A$ compared to $N=6$. As both the number of particles and the energy increase in the Toda lattice, the number of dominant frequencies contributing to the evolution of the first normal mode, $Q_1(t)$, grows dramatically, making it increasingly challenging to identify all frequencies and their origins. In Fig. \ref{fig: omega123_32}(b), we illustrate the emergence of additional frequencies and their amplitudes, that gradually grow with $A$, forming a  `firework-like' pattern. In blue colour are shown the frequencies closer to the harmonic limit. The hierarchy of the frequencies is initially led by $\Omega_1, \Omega_2 - \Omega_1, $ and $\Omega_3 - \Omega_2$. As these frequencies drift away from their harmonic values, additional frequencies of progressively smaller amplitudes emerge.  This hierarchy is maintained across all energy levels, giving rise to the interesting spectral pattern shown in Fig. \ref{fig: omega123_32}(b).

\begin{figure} 
    \centering
    \includegraphics[width=0.95\linewidth]{ 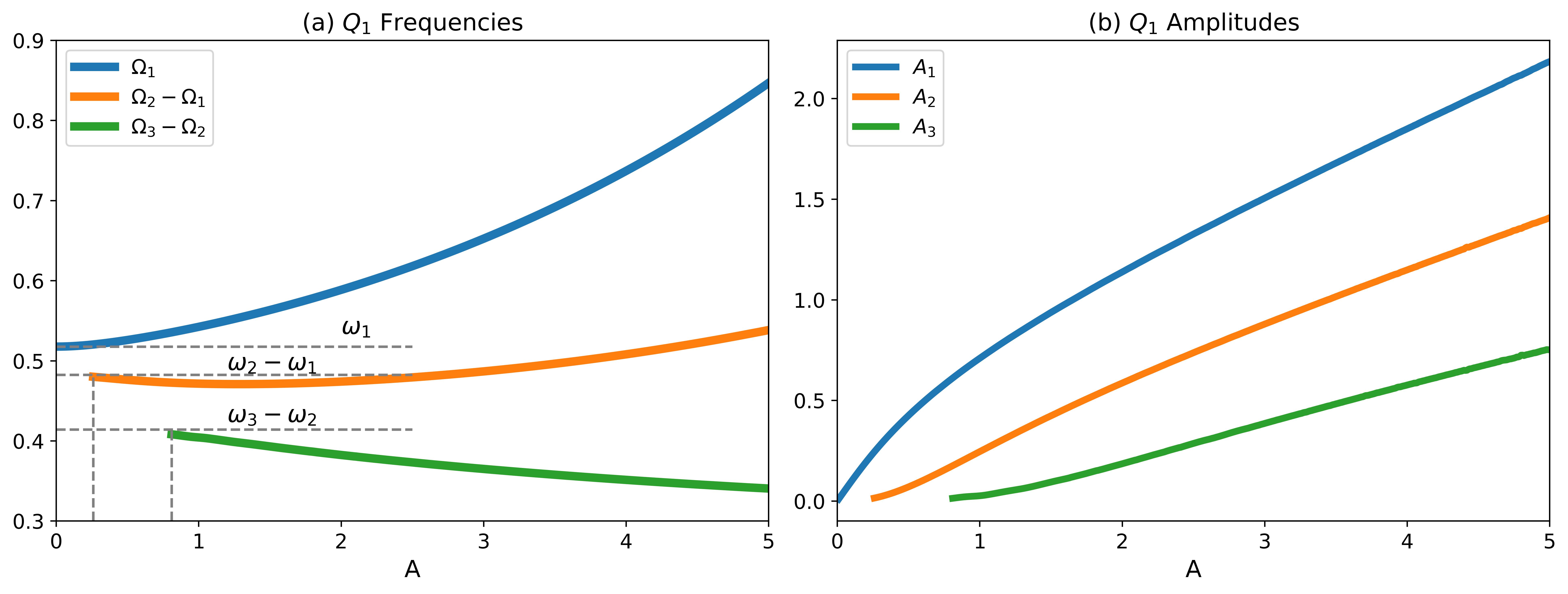}\\
    \includegraphics[width=0.95\linewidth]{ 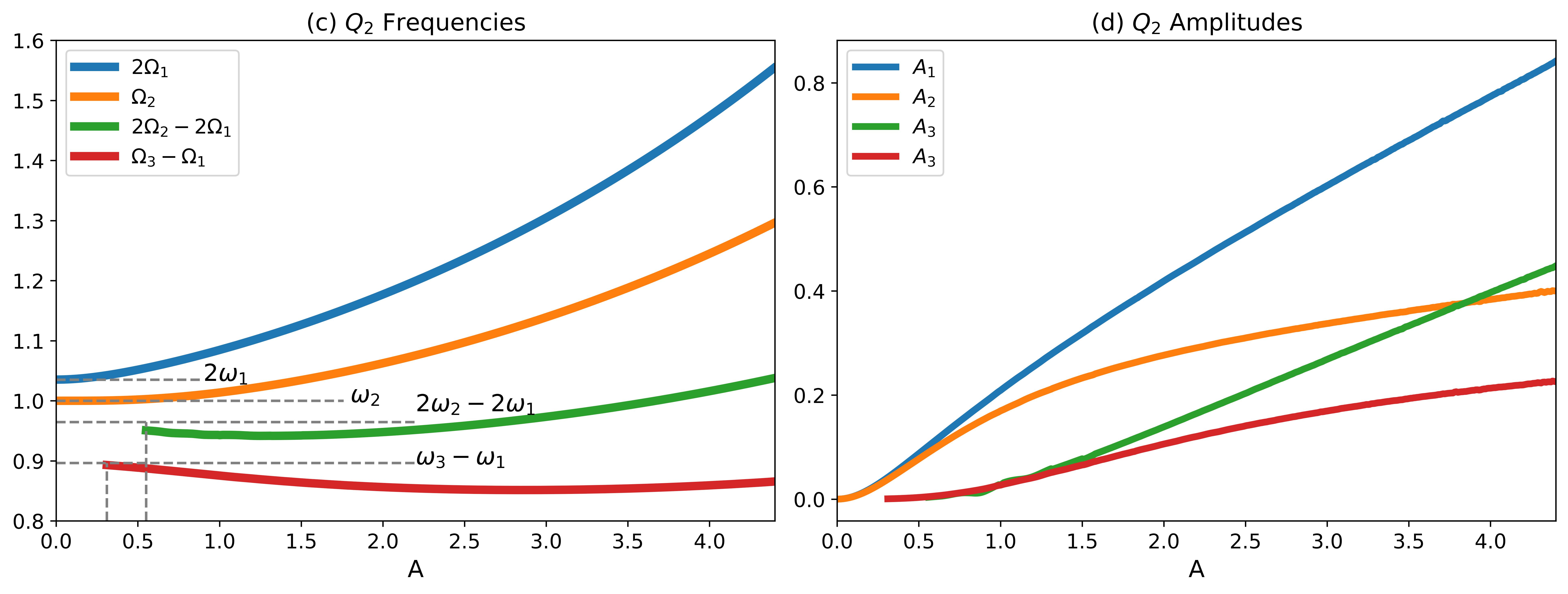}
    \includegraphics[width=0.95\linewidth]{ 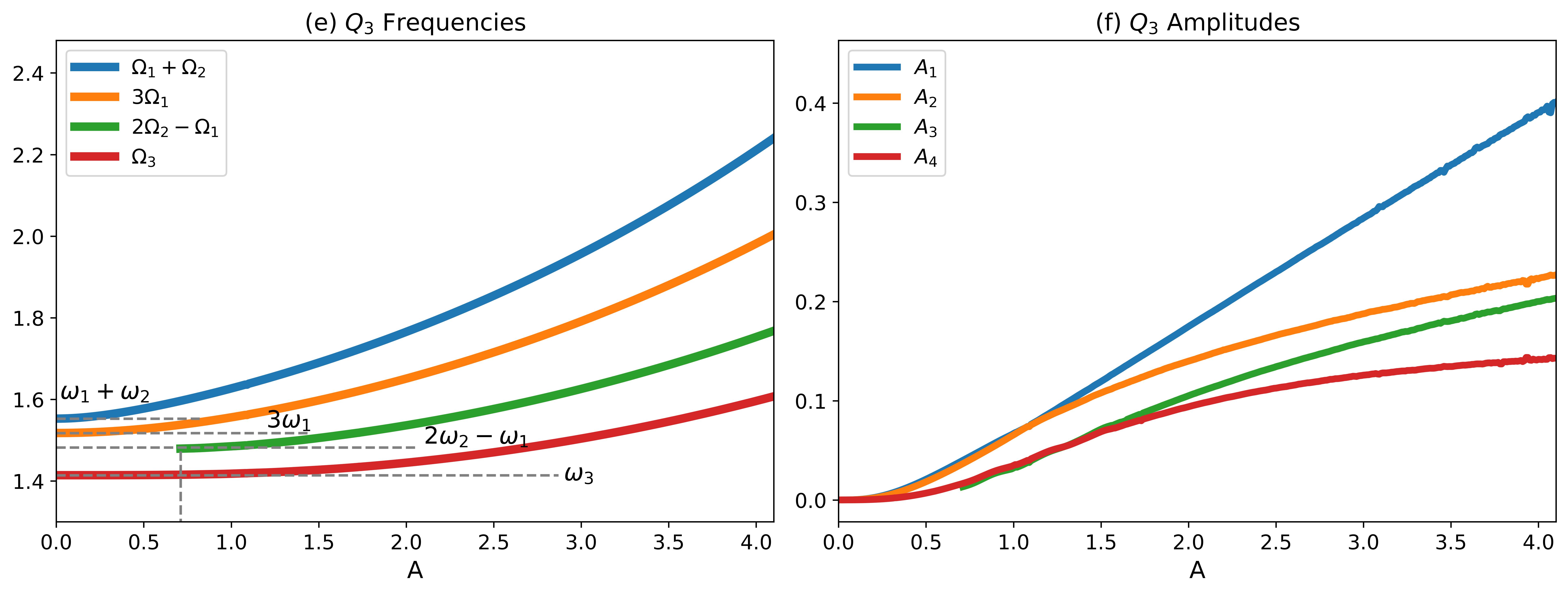}
    \caption{ Main frequencies and their corresponding amplitudes for the system \eqref{eqns} with $N=6$, as the initial amplitude $A=Q_1(0)$ is increased.  Left panels: the frequencies of $Q_1(t)$, $Q_2(t)$ and $Q_3(t)$, respectively. Right panels: the corresponding frequency amplitudes, using same colours as in the left panels. }
    \label{fig: omega}
\end{figure}

 \begin{figure} 
    \centering
    \includegraphics[width=0.45\linewidth]{ 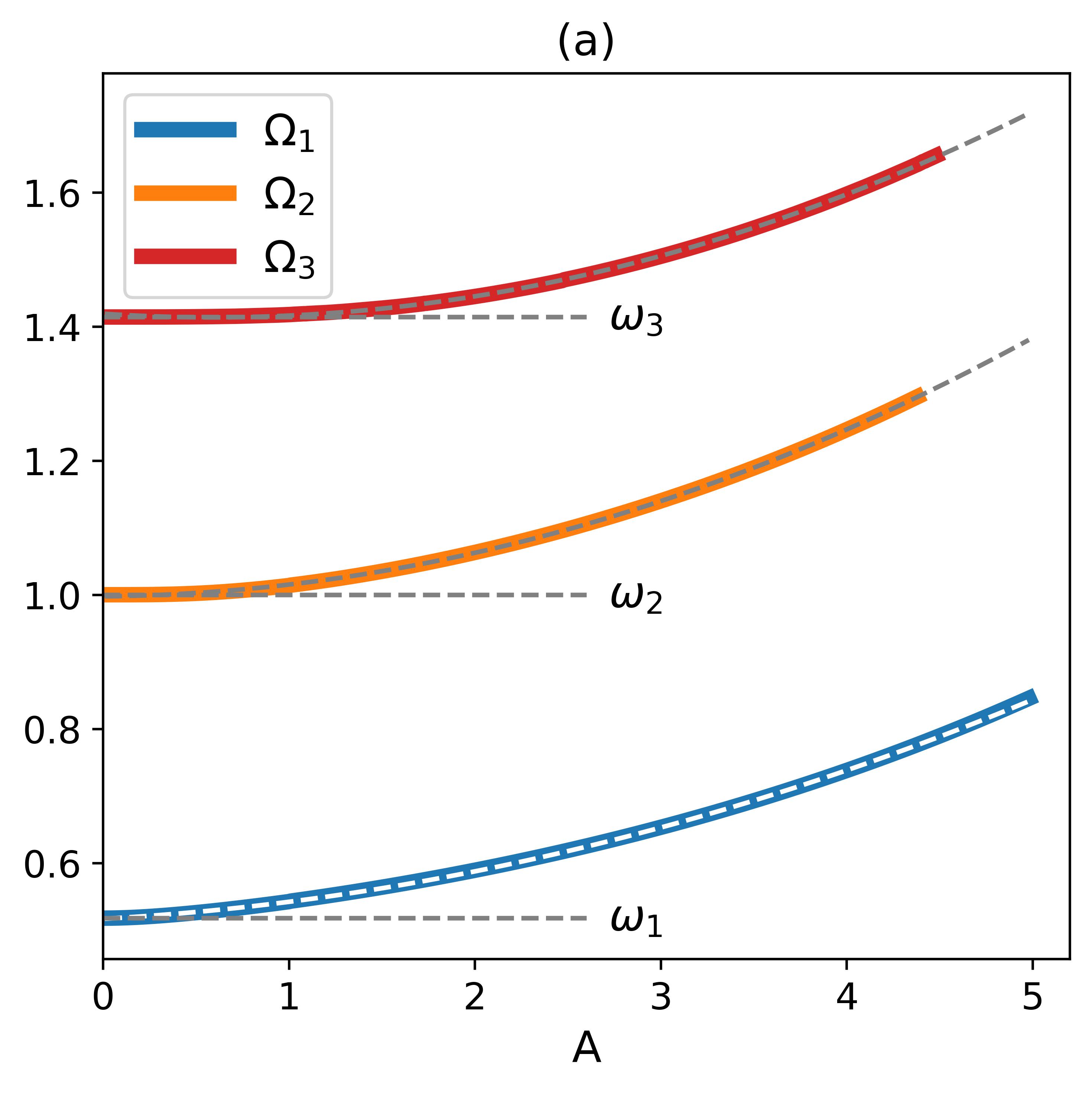}
    \includegraphics[width=0.45\linewidth]{ 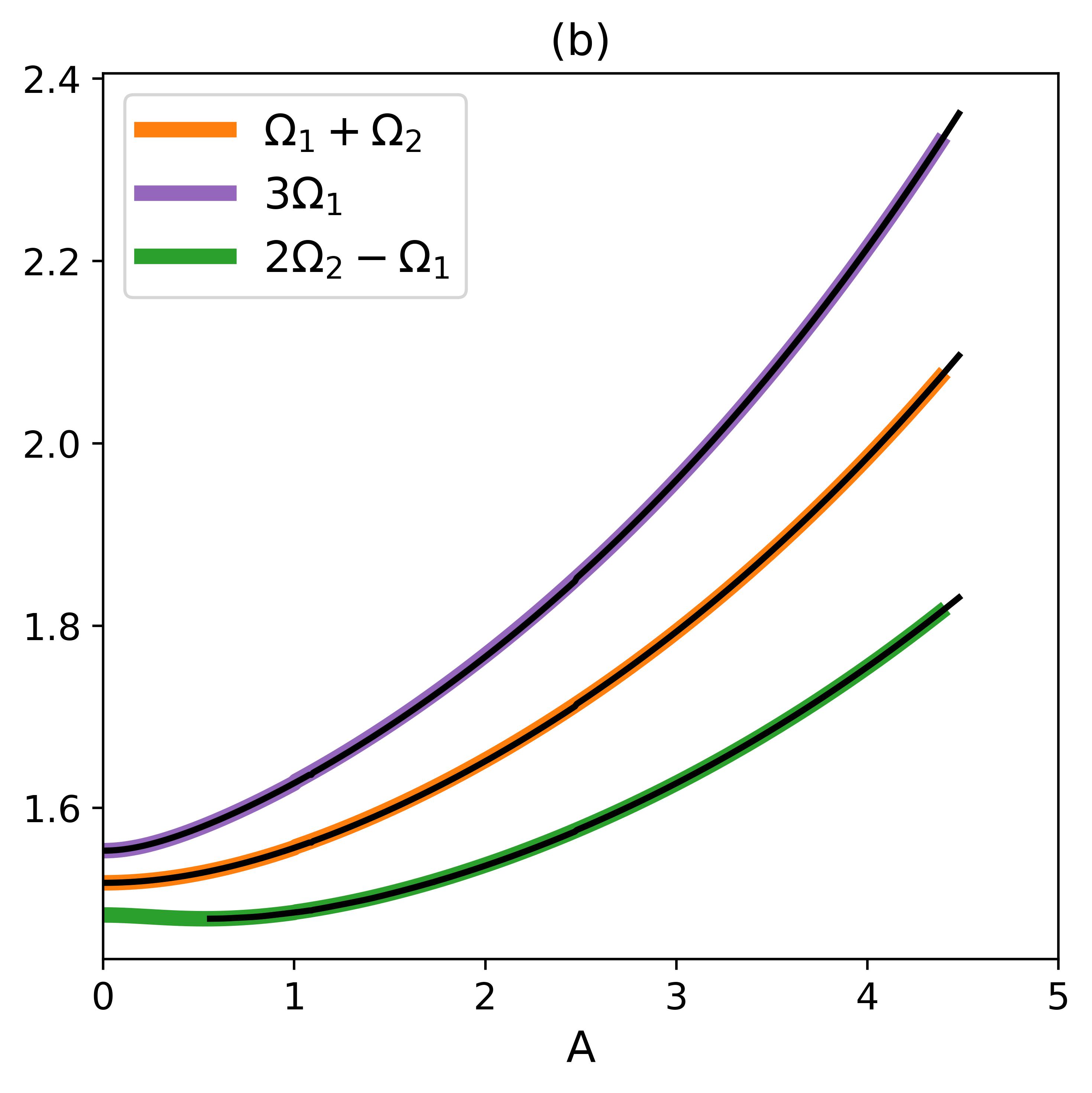}
    \caption{$N=6$: (a) The frequency generators $\Omega_1, \Omega_2$ and $\Omega_3$ versus the initial amplitude $A$ as they detune from their harmonic counterparts. The fitting dashed lines are $\Omega_q^{fit} = a_q A^2 + b_qA + \omega_q$, where $a_1 \approx 0.01, a_2\approx 0.015, a_3 \approx 0.0158$ and $b_1 \approx 0.0158, b_2\approx 0.00275, b_3 \approx -0.0186$. (b) A verification test: In colour are the three most dominant frequencies of $Q_3(t)$ obtained from FFT, while the black lines are the corresponding linear combinations of $\Omega_1$ and $\Omega_2$, extracted from $Q_1(t)$ and $Q_2(t)$, respectively.  }
    \label{fig: omega123}
\end{figure}

 \begin{figure} 
    \centering
   \includegraphics[height=6.2cm]{ 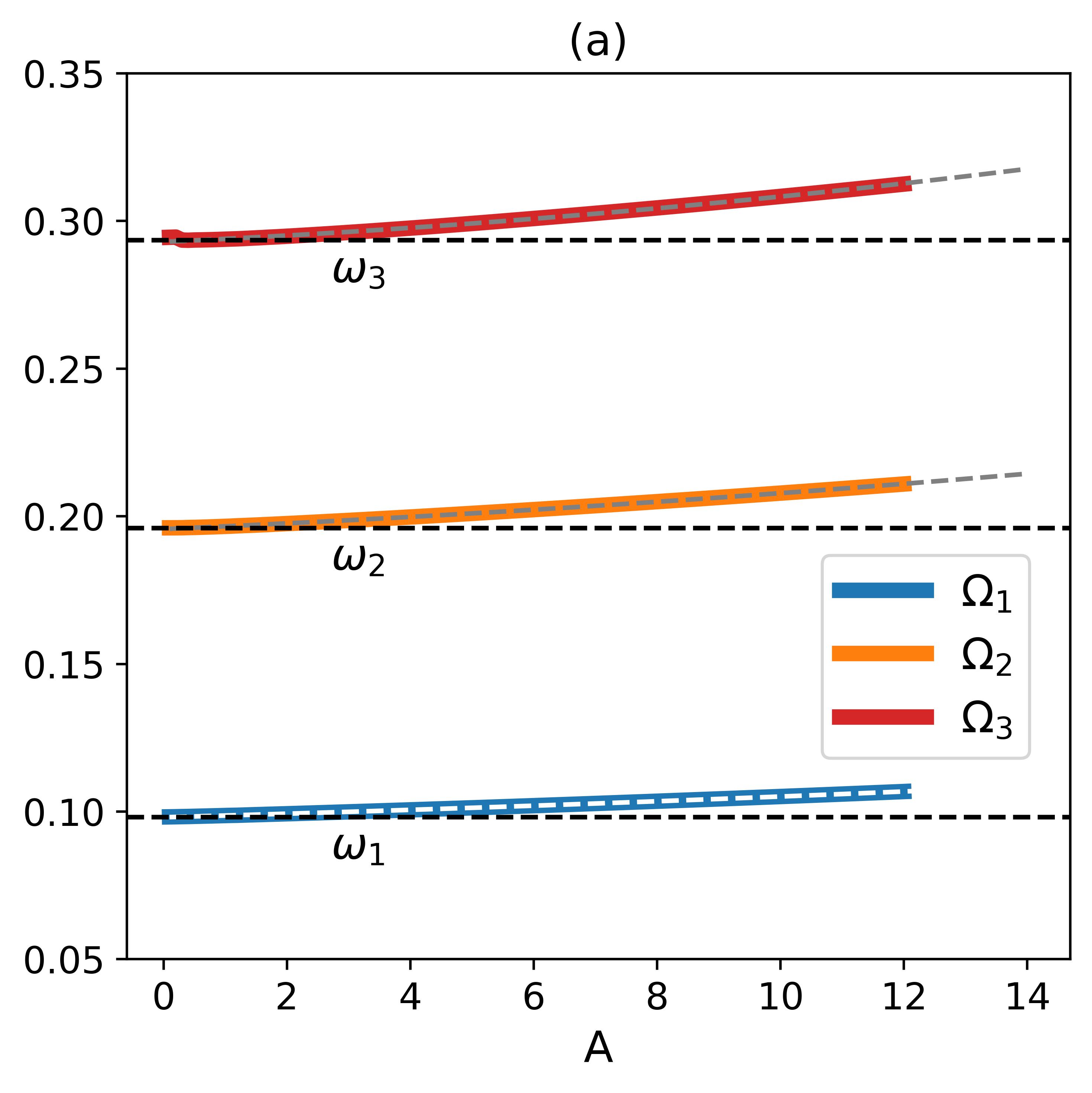}
\includegraphics[height=6.2cm]{ 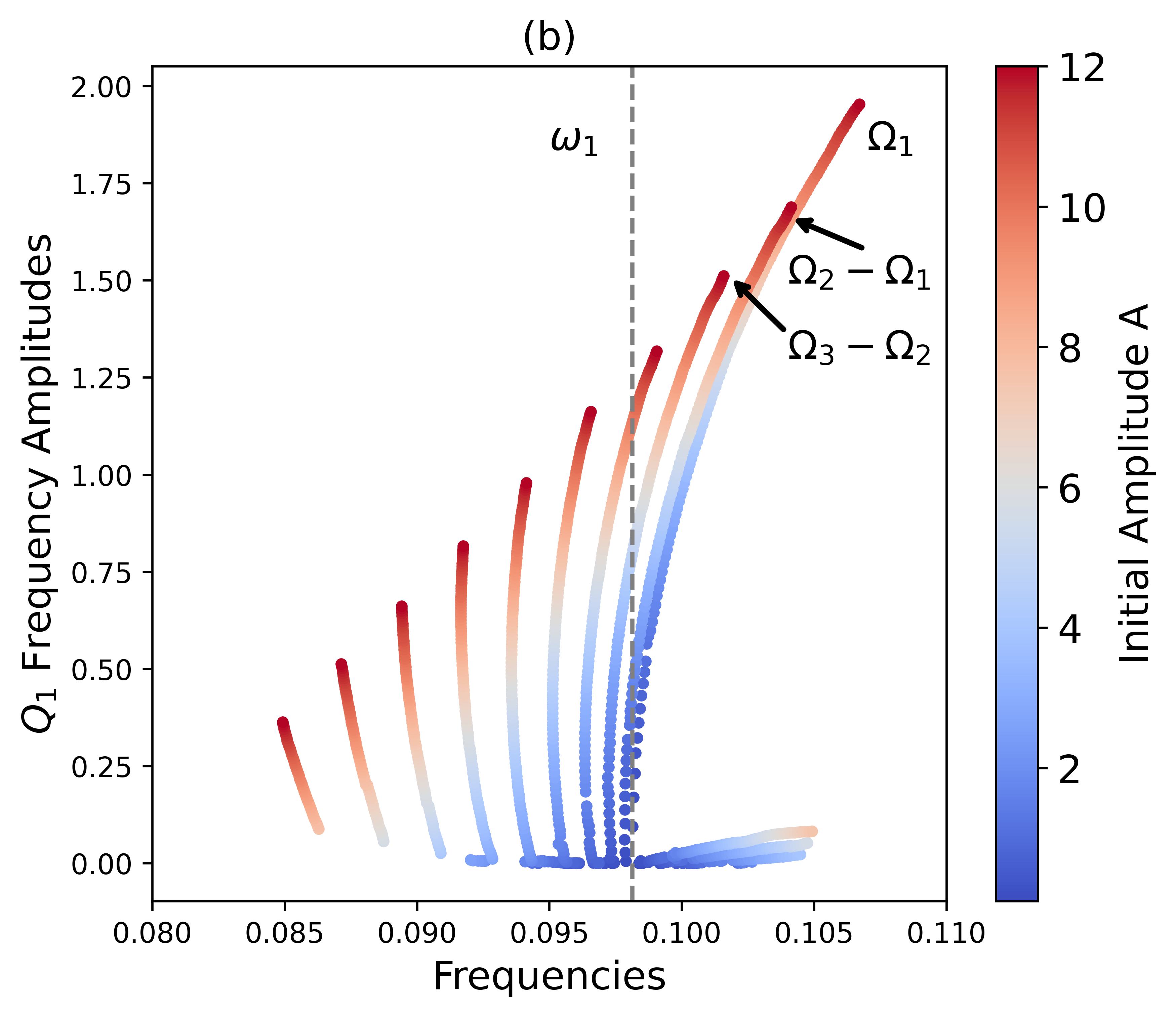}
\caption{$N=32$: (a) The frequency generators $\Omega_1, \Omega_2$ and $\Omega_3$ versus the initial amplitude $A$ as they detune from their harmonic counterparts. The fitting dashed lines are $\Omega_q^{fit} = a_q A^2 + b_qA + \omega_q$, where $a_1 \approx 1.24 \cdot 10^{-5}, a_2\approx 3.15 \cdot 10^{-5}, a_3 \approx 5.7 \cdot 10^{-5}$ and $b_1 \approx 5.79 \cdot 10^{-4} , b_2\approx 9.11 \cdot 10^{-4}, b_3 \approx 9.62 \cdot 10^{-4}$.
(b) Colour map showing the consecutive emergence of frequencies in $Q_1(t)$ together with their amplitudes, as the initial amplitude $A=Q_1(0)$ of the first normal mode increases. In blue are the low energies and in red the higher energies.  }
    \label{fig: omega123_32}
\end{figure}

\newpage

\section{Conclusion}
In this work, we explored the Toda model with a particular focus on the frequency spectrum of its solutions in the space of normal modes, when the first normal mode is initially excited. An interesting finding is that the harmonic limit of the Toda model does not exactly correspond to the coupled harmonic oscillators, but to a `triangular' solvable system \eqref{recurrence} that is a truncation of the FPUT--$\alpha$ model by including only its `lower triangle' cubic mode interactions $n,m, |n-m|$. Its first equation describes a single harmonic oscillator, while each subsequent equation is built upon the previous ones. 
Through a recursive process, we reveal  sequences of frequencies which form the sets $\mathcal{D}_q$. These sets are recursively constructed and consist of combinations of the linear frequencies. These trees describe the oscillatory behaviour of the Toda model, as well as that of FPUT--$\alpha$ in this energy limit. 
The most strongly resonant frequencies for each mode $q$ are the linearly resonant $k-$wave interactions between $q$ and $(k-1)$ distinct modes $q_i < q, i= 1, \ldots, k-1$, which we rank according to their proximity to $\omega_q$. 
An interesting  finding is that among all possible $k-$tuples satisfying $q= \sum k_i q_i$ the most resonant ones are the triplets $(\omega_1, \omega_{q-1}, \omega_q )$, as shown in Lemma \ref{st: lemma about best resonance}. 
We then examine their corresponding amplitudes and analyse their properties. We find that the largest amplitudes always correspond to linearly resonant to $\omega_q$ frequencies $ \sum k_i \omega_{q_i}$, all scaling like $A^q N^{(q-1)/2}$, in  accordance with $q$--breather scaling laws.}

Lastly, we numerically studied approximated normal mode solutions via their most dominant frequencies at moderate amplitudes, calculated the drift of the main frequencies from their harmonic counterparts  and demonstrated that dominant frequencies can be obtained as linear combinations of some generator frequencies.   The last figure of the section shows the successive emergence of new frequencies in the solution of mode $q=1$ as the initial amplitude increases, giving rise to a `firework-like' pattern.

In the scope of this  work we examined  the initial excitation of the first normal mode. These conditions, while highly specific, are very illustrative of the energy transfers and interactions between normal modes. A natural avenue of generalisation is considering more abstract initial conditions; indeed, we are currently working on expanding the   formulation  when any mode is initially excited. It would be particularly fascinating to determine the asymptotics and the amplitude hierarchy under more generic conditions.

\begin{appendix}

\section{Appendix  }
\subsection{Taylor's expansion in Toda's Hamiltonian \label{appendixA}}

The $m$-th term of Taylor's expansion in the Toda Hamiltonian yields the following, together with the  selection rules,
\begin{align*} \label{dxnmderivation}
\sum _{n=0}^{N-1} (\delta q_n)^m &= 
 \sqrt{\frac{2}{{N}}}^m \sum_{\mathbf{k}}  \Tilde{Q}_{k_1} \cdot \ldots \cdot \Tilde{Q}_{k_m} \sum _{n=0}^{N-1} \cos{ \frac{(2n+1) k_1 \pi  }{2N}} \cdot \ldots \cdot \cos{ \frac{(2n+1) k_m \pi  }{2N}}    \\
 &= \frac{1}{\sqrt{2^m N^m}} \sum_{\mathbf{k}} \sum _{ \mathbf{\sigma } \in \{ -1, +1 \} ^m }  \Tilde{Q}_{k_1} \cdot \ldots \cdot \Tilde{Q}_{k_m} e^{ \frac{i \pi <\sigma , \mathbf{k}> }{2N}}  \sum _{n=0}^{N-1} e^{ \frac{i \pi n <\sigma , \mathbf{k}> }{N} }  \quad.
\end{align*}
The selection rules stem from the term 
\begin{align}
     \sum _{n=0}^{N-1} e^{ \frac{i \pi n <\sigma , \mathbf{k}> }{N} } = \frac{1 - e^{i \pi  <\sigma , \mathbf{k}> }}{1- e^{ \frac{i \pi n <\sigma , \mathbf{k}> }{N} }}    
\end{align}
explicitly when the denominator vanishes, i.e. for $<\sigma , \mathbf{k}> = \pm 2 l N $, $l = 1, \ldots, \lfloor \frac{m-1}{2} \rfloor$. At those $l$ values, the coefficient in front of the trigonometric terms becomes  $e^{ i l \pi} = (-1)^l$ and
\begin{align*} 
\sum _{n=0}^{N-1} (\delta q_n)^m = \frac{1}{\sqrt{2^m N^m}} \sum_{\mathbf{k}}  \Tilde{Q}_{k_1} \cdot \ldots \cdot \Tilde{Q}_{k_m} \cdot N \cdot \sum _{ \mathbf{\sigma } \in \{ -1, +1 \} ^m }   \sum _{l=0}^{ \lfloor \frac{m-1}{2} \rfloor} (-1)^l   \delta_{ <\sigma , \mathbf{k}>, \pm 2lN}  \quad.  
\end{align*}

Hence, we get the selection rule coefficient $C^{(m)}$ (\ref{cm}), well-known as 
\begin{align} \label{cm345}
C^{(2)}_{ k_1,k_2 } &= 2 \delta_{k_1,k_2 } \nonumber \\
C^{(3)}_{ k_1,k_2, k_3 } &=  \sum _{  \pm   } \left( \delta_{ \pm  k_1 \pm k_2 \pm  k _3, 0 } - \delta_{ \pm  k_1 \pm k_2 \pm  k _3 , \pm 2N }  \right) \nonumber \\
C^{(4)}_{ k_1,k_2, k_3 , k_4} &=  \sum _{  \pm   } \left( \delta_{ \pm  k_1 \pm k_2 \pm  k _3 \pm  k _4, 0 } - 
\delta_{ \pm  k_1 \pm k_2 \pm  k _3 \pm  k _4 , \pm 2N }  \right)  \nonumber 
\end{align}    
for the $\alpha$ and $\beta$-- FPUT models. Note that the definition of the selection rule coefficient $C^{(m)}$ here differs from literature's on the sign of the first mode number $k_1$, which produces an extra factor $2$, compensated by $1/2$ in 
the Hamiltonian (\ref{B2a}).

\subsection{The number of terms in \texorpdfstring{($\delta q_n)^m$}{}} \label{appendixB}

\begin{lemma}
    The number of terms $\mathcal{N}^{(m)}$ in the order $m$ coupler $C_{\mathbf{k}_{m}}^{(m)}$ is expressed either explicitly or recursively by the following formulae:
    \begin{equation}
    \label{num_of_terms_exp}
        \mathcal{N}^{(m)} = \frac{2^{m-1}(N-1)}{N}\left[(N-1)^{m-1} + (-1)^{m}\right]  
    \end{equation}
    \begin{equation}
    \label{num_of_terms_rec}
        \mathcal{N}^{(m)} = 2(N-1)\left[\mathcal{N}^{(m-1)} + (-2)^{m-2}\right]
    \end{equation}
    
\end{lemma} 
\begin{proof}
    We aim to find an expression for the number of terms produced by the coupler, which is determined by the number of combinations $(\bm\sigma, \mathbf{k_{m}})$, where $k_{i} \in \{1, \dots, N-1\}$ for each $k_{i} \in \mathbf{k_{m}} = \{k_{1}, \dots, k_{m}\}$, and each $\sigma_{i} = \pm 1$ for each $\sigma_{i} \in \bm \sigma = \{-1, 1\}^{m}$.
    \\[1em]
    Thus, $\mathcal{N}^{(m)}$ counts the number of pairs $(\bm \sigma, \mathbf{k_{m}})$ such that
    \begin{equation}
        \sum_{i=1}^{m}\sigma_{i}k_{i} \equiv 0 \quad\text{(mod $2N$),}
    \end{equation}
    where each summand $\sigma_{i}k_{i} \in \{\pm 1, \dots, \pm (N-1)\}$. By constructing the generating function 
    \begin{equation}
        g(z) = \sum_{k=1}^{N-1}\left(z^{k} + z^{-k}\right),
    \end{equation}
    we may identify the number of combinations of each possible value $\langle \bm \sigma, \mathbf{k}_{m}\rangle = j$ by examining the coefficient of the order $j$ term in $g(z)^{m}$. To count the number of pairs $(\bm \sigma, \mathbf{k}_{m})$ satisfying $\langle\bm\sigma, \mathbf{k}_{m}\rangle \equiv 0$ (mod $2N$), we are only concerned with the cases in which $j \equiv 0$ (mod $2N$). That is,
    \begin{equation}
        \mathcal{N}^{(m)} = \sum_{j \equiv 0 \text{ (mod $2N$)}}c_{j}
    \end{equation}
    where
    \begin{equation}
        g(z)^{m} = \sum_{j = m(1-N)}^{m(N-1)}c_{j}z^{j}.
    \end{equation}
    By leveraging properties of roots of unity, we find that
    \begin{equation}
        \frac{1}{2N}\sum_{r=0}^{2N-1}\zeta^{mr} = \delta_{m\equiv0\text{ (mod $2N$)}},
    \end{equation}
    where $\zeta = e^{\pi i/N}$ is a primitive $2N$-th root of unity. We are then able to use this to find that
    \begin{equation}
    \label{N_in_g}
        \frac{1}{2N}\sum_{r=0}^{2N-1}g(\zeta^{r})^{m} = \mathcal{N}^{(m)}.
    \end{equation}
    We then define a new function
    \begin{equation}
        h(r) = \sum_{k=1}^{N-1}\zeta^{rk},
    \end{equation}
    which we can express as a geometric series while $r \not\equiv 0$ (mod $2N$).
    \begin{equation}
        h(r) = \frac{(-1)^{r} - \zeta^{r}}{\zeta^{r} - 1}
    \end{equation}
    Note that we can express $g(\zeta^{r})$ in terms of $h(r)$ by $g(\zeta^{r}) = h(r) + h(-r)$.
    \\[1em]
    For odd $r=2p+1$, we have that
    \begin{align*}
        h(2p+1) + h(-2p-1) &= \frac{1 + \zeta^{2p+1}}{1 - \zeta^{2p+1}} - \frac{1 + \zeta^{-2p-1}}{\zeta^{-2p-1} - 1}\\
        &= \frac{1 + \zeta^{2p+1} - \zeta^{2p+1} - 1}{1 - \zeta^{2p+1}}\\
        &= 0,
    \end{align*}
    so $g(\zeta^{r})$ is zero for odd $r$. For even $r=2p$, we have that 
    \begin{align*}
        h(2p) &= \frac{(-1)^{2p} - \zeta^{2p}}{\zeta^{2p} - 1} = - \frac{\zeta^{2p} - 1}{\zeta^{2p} - 1} = -1,
    \end{align*}
    thus, $g(\zeta^{r}) = -2$. Finally, when $r=0$, $g(\zeta^{r})$ is found trivially to be $2(N-1)$. That is,
    \begin{equation}
        g(\zeta^{r}) = \begin{cases}
            2(N-1) \quad&\text{for $r=0$}, \\[0.25em]
            -2 &\text{for even $r$}, \\[0.25em]
            0 &\text{for odd $r$.}
        \end{cases}
    \end{equation}
    This may then be substituted into \eqref{N_in_g} to derive an expression for $\mathcal{N}^{(m)}$ in terms of $N$ and $m$ to find the following formula as seen in \eqref{num_of_terms_exp}.
    \begin{align}
        \mathcal{N}^{(m)} &= \frac{2^{m-1}(N-1)}{N}\left[(N-1)^{m-1} + (-1)^{m}\right]
    \end{align}
    It can be easily verified that this formula also satisfies the recursive relation seen in \eqref{num_of_terms_rec} as required.
\end{proof}

\section{Equations of motion} \label{AppendixEqs}

In this section, we present the explicit form of the equations \eqref{eqns}. 
\begin{small}
\begin{equation*}
\label{eq: equations}
   \begin{split}
       \ddot{\tQ}_1 &= \omega_1^2 \Bigg\{-\tQ_1 - \sqrt{\frac{2}{N}}\sum\limits_{i=1}^{N-2}\widetilde{Q}_i\widetilde{Q}_{i+1} -
       \frac{1}{N}\Big[\sum\limits_{i,j=1}^{N-
3}\tQ_i\tQ_j\tQ_{1+i+j} + \sum\limits_{i,j=1}^{N-1}\tQ_i\tQ_j\tQ_{1+i-j}\\&-\frac13\sum\limits_{i,j=1}^{N-1}\tQ_i\tQ_j\tQ_{2N - 1-i-j} -\frac13\sum\limits_{i,j=3}^{N-1}\tQ_i\tQ_j\tQ_{2N + 1-i-j} \Big]+\ldots\Bigg\}\\
       \ddot{\tQ}_2 &= \omega_2^2\Bigg\{-\tQ_2 - \sqrt{\frac{1}{2N}}
       \left[2\sum\limits_{i=1}^{N-3}\widetilde{Q}_i\widetilde{Q}_{i+2} +\widetilde{Q}_1^2 - \tQ_{N-1}^2\right]- \frac{1}{N}\Big[\sum\limits_{i,j=1}^{N-4}\tQ_i\tQ_j\tQ_{2+i+j} \\&+\sum\limits_{i,j=1}^{N-2}\tQ_i\tQ_j\tQ_{2+i-j} - \frac{1}{3}\sum\limits_{i,j=1}^{N-1}\tQ_i\tQ_j\tQ_{2N-2-i-j} - \frac{1}{3}\sum\limits_{i,j=4}^{N-1}\tQ_i \tQ_j\tQ_{2N+2-i-j}\Big]+\ldots\Bigg\}\\
       \vdots\\
\end{split}
       \end{equation*}
       \begin{equation*}
           \begin{split}
       \ddot{\tQ}_q &= - \omega^2_q \Bigg\{  \tQ_q   +\frac{1}{\sqrt{2N}}\left[2\sum\limits_{i=1}^{N-q-1}\tQ_i\tQ_{i+q} + \sum\limits_{i=1}^{q-1}\tQ_{i}\tQ_{q-i}-\sum\limits_{i=N+1-q}^{N-1}\tQ_{i}\tQ_{2N-q-i}\right] \nonumber\\
       +&\frac{1}{N}\Bigg[\frac{1}{3}\sum\limits_{i,j=1, i+j<q}^{q-2}\tQ_{i}\tQ_{j}\tQ_{q-i-j} + \sum\limits_{i,j=1}^{N-2-q}\tQ_i\tQ_j\tQ_{i+j+q} + \sum\limits_{i,j=1}^{N-1}\tQ_i\tQ_j\tQ_{q+i-j} \\-&\frac{1}{3}\sum\limits_{i,j=1, i+j<2N-q}^{N-1}\tQ_i\tQ_j\tQ_{2N-q-i-j} 
       -\sum\limits_{i,j=N+1-q}^{N-1}\tQ_i\tQ_j\tQ_{i+j+q-2N} \\-& \frac{1}{3}\sum\limits_{i,j=q+2}^{N-1}\tQ_i\tQ_j\tQ_{2N+q-i-j}\Bigg] + \ldots\Bigg\}\\
       \vdots\\
       \ddot{\tQ}_{N-2} &= \omega_{N-2}^2\Bigg\{-\tQ_{N-2} - \sqrt{\frac{1}{2N}}\left[2\tQ_{1}\tQ_{N-1} +\sum\limits_{i=1}^{N-3}\tQ_{i}\tQ_{N-2-i} -\sum\limits_{i=3}^{N-1}\tQ_{i}\tQ_{N+2-i}\right]\\&-\Big[\tQ_1^2\tQ_{N-1}  + \frac{1}{3}\sum\limits_{i,j=1}^{N-4}\tQ_i\tQ_j\tQ_{N-2-i-j} - \frac{1}{3}\sum\limits_{i,j=1}^{N-1}\tQ_i\tQ_j\tQ_{N+2-i-j} \\&- \sum\limits_{i,j=1}^{N-1}\tQ_i\tQ_j\tQ_{i+j-N-2}\Big] + \ldots\Bigg\}\\
       \ddot{\tQ}_{N-1} &=\omega_{N-1}^2\Bigg\{-\tQ_{N-1} -\sqrt{\frac{1}{2N}}\left[\sum_{i=1}^{N-2}\tQ_{i}\tQ_{N-1-i} -\sum\limits_{i=2}^{N-1}\tQ_{i}\tQ_{N+1-i}\right]\\&-\frac{1}{N}\Big[\tQ_{1}^2\tQ_{N-1} +\frac{1}{3}\sum\limits_{i,j=1}^{N-1}\tQ_i\tQ_j\tQ_{N-1-i-j} - \frac{1}{3}\sum\limits_{i,j=1}^{N-1}\tQ_i\tQ_j\tQ_{N+1-i-j}\\& + \sum\limits_{i,j=1}^{N-1}\tQ_i\tQ_j\tQ_{i+j-1-N} \Big] + \ldots\Bigg\}.
   \end{split}
\end{equation*}
\end{small}
 \section{Proof of Lemma \ref{st: lemma about best resonance}}
 \label{sec: proof}
 
    We will leverage our proof on the following two inequalities: for $x,y\in[0,1]$, 
    \begin{enumerate}
        \item $\sin\left(\frac{\pi k x}{2}\right)\le k\sin\left(\frac{\pi x}{2}\right)$ for $k\ge 1$;
        \item $\sin\left(\frac{(x+y)\pi}{2}\right)\le \sin\left(\frac{\pi x}{2}\right) +\sin\left(\frac{\pi y}{2}\right)$, provided $x+y\in[0,1]$ as well.
    \end{enumerate}
    Since we are dealing with a $k$-wave approximation, we have $q = \sum k_n q_n$. Therefore, inequalities 1 and 2 imply $\sinq{q}<\sum\limits_n\sinq{k_nq_n}$, meaning we ``overshoot" the mark in any case; and need to do it as minimally as possible. 

    For three or more elements in the partition it holds that \begin{equation*}
        \begin{split}
            \sinq{q} &= \sinq{(k_1q_1+k_2q_2+k_3q_3)}< \sinq{k_1q_1} + \sinq{(k_2q_2 + k_3q_3)}\\&<\sinq{k_1q_1} + \sinq{k_2q_2} + \sinq{k_3q_3}.
        \end{split}
    \end{equation*}

   hence, $q$ must be represented as a sum of two elements $q = k_1q_1 + q_2 k_2$. Then 
    \[
    \sinq{q}< \sinq{k_1 q_1} + \sinq{k_2 q_2}\le k_1\sinq{q_1} + k_2\sinq{q_2}.
    \]
    We are best served not taking the $k_1$ and $k_2$ out of the $\sin$ functions in the expression above; thus,  $k_1 = k_2=1$, $q = q_1 + q_2$ and we look to minimise the absolute value of the expression $\sinq{q} - \sinq{q_1} - \sinq{(q-q_1)}$. The derivative of this expression with respect to $q_1$ is $\frac{\pi  \left(\cos \left(\frac{\pi  q_1}{2 N}\right)-\cos \left(\frac{\pi  (q-q_1)}{2 N}\right)\right)}{2 N}$, which, for permitted values of the variables involved, turns 0 when $q_1 = \lfloor q/2\rfloor$. The second derivative with respect to $q_1$ is $-\frac{\pi ^2 \left(\sin \left(\frac{\pi  (q-q_1)}{2 N}\right)+\sin \left(\frac{\pi  q_1}{2 N}\right)\right)}{4 N^2}$ and is clearly negative, making $\lfloor q/2\rfloor$ a maximum (among natural numbers). Therefore, minima are achieved when $q_1 = 1$ or $q_1 = q-1$ (clearly, there is no difference between these two cases).

\end{appendix}


\paragraph{Funding Statement}
H.C. and N.B. were supported by the EPSRC grant UKRI3307 {\it Ergodicity and Lyapunov Exponents in Many-Body Hamiltonian Systems}.

\paragraph{Competing Interests}
The authors have no relevant financial or non-financial interests to disclose.

\paragraph{Data Availability Statement}
Data is not included in the manuscript but is available upon request.

\paragraph{Ethical Standards}
The research meets all ethical guidelines, including adherence to the legal requirements of the UK.

\paragraph{Author Contributions}
Conceptualization: H.C. Methodology: H.C, E.D,N.B. Data curation: E.D, H.C.  Data visualisation: E.D, N.B, H.C.  Writing original draft: E.D, H.C, N.B.  All authors approved the final submitted draft.

\bibliographystyle{plain} \bibliography{example}

\end{document}